\documentclass[journal]{IEEEtran}

\usepackage{cite}
\usepackage{amsmath,amsthm}
\usepackage{newtxtext,newtxmath}
\usepackage{graphicx}
\usepackage{booktabs}
\usepackage{multirow}
\usepackage{array}
\usepackage{enumitem}
\usepackage{xcolor}
\definecolor{tmmblue}{rgb}{0.08,0.32,0.62}
\PassOptionsToPackage{hyphens}{url} \usepackage[colorlinks=true,allcolors=tmmblue]{hyperref}

\newtheorem{proposition}{Proposition}
\newtheorem{corollary}{Corollary}

\newcommand{\unitvec}{\mathcal{N}}
\newcommand{\parhead}[1]{\par\vspace{1pt}\noindent\textbf{#1}}

\begin{document}
\bstctlcite{IEEEexample:BSTcontrol}

\title{Evaluating and Controlling Query-Encoder Updates for a Fixed Image Index}

\author{Zijun~Long,~\IEEEmembership{Member,~IEEE,} Quan~Zhou,~\IEEEmembership{Senior~Member,~IEEE,}\\
Congwen~Liang, Yaoyu~Jiang, and~Mohammad~Shahidehpour,~\IEEEmembership{Life~Fellow,~IEEE}%
\thanks{Z.~Long, Q.~Zhou, and Y.~Jiang are with the College of Electrical and Information Engineering, Hunan University, Changsha 410082, China (e-mail: longzijun@hnu.edu.cn; zquan@hnu.edu.cn; yaoyujiang@hnu.edu.cn).}%
\thanks{C.~Liang is with the College of Finance and Statistics, Hunan University, Changsha 410082, China (e-mail: LDArubyDBU@hnu.edu.cn).}%
\thanks{M.~Shahidehpour is with the Department of Electrical and Computer Engineering, Illinois Institute of Technology, Chicago, IL, USA (e-mail: ms@illinoistech.edu).}%
\thanks{Corresponding author: Quan~Zhou (e-mail: zquan@hnu.edu.cn). Protocol logs, full ablations, pooling stress tests, generative-encoder diagnostics, and human audit tables are provided in the accompanying Supplementary Material. Code and evaluation scripts are available at \url{https://github.com/longkukuhi/fixed-index-query-updates}.}}

\markboth{IEEE TRANSACTIONS ON MULTIMEDIA}%
{LONG \MakeLowercase{\textit{et al.}}: EVALUATING AND CONTROLLING QUERY-ENCODER UPDATES FOR A FIXED IMAGE INDEX}

\IEEEaftertitletext{\vspace{-24pt}}
\maketitle

\begin{abstract}
Re-encoding large image galleries is costly, so multimodal retrieval systems often update only the query encoder over a frozen image index. Yet one query update alters rankings across every shared collection, risking illusory source gains and silent target regressions. We pair cross-collection auditing with source-only sizing---without target selection data or extra online passes---across four dual encoders and four collections up to 542,246 images. First, uncalibrated baselines confound weight learning with centering: subtracting a source query mean from an unmodified encoder explains 42\% to 144\% of apparent source Recall@5 gains over native encoders, while matched calibration reverses negative uncalibrated changes on two contrastive models. Second, cheap target proxies mislead deployment checks: under matched calibration, default updates lose 2.06 to 2.41 full-catalog Recall@5 points on VisualNews across three models, whereas 5,000-image uniform sampling and coarse quantization distort changes in catalog-dependent directions and flip disjoint queries. Positive-preserving pooling from the calibrated original guarantees a one-sided upward bound on paired recall changes and recovers exact full-catalog Recall@1 to Recall@10 for moderate updates at under 0.4\% catalog cost. Third, cross-collection losses stem largely from update overshoot. Selected solely on source development data, halving the default CLIP ViT-L/14 adapter reverses its VisualNews regression into a +0.73-point Recall@5 gain over the calibrated original, +3.13 above the default update; text-tower interpolation adds +6.36 source points, and fixed-weight distillation caps source negative flips below 0.6\%.
\end{abstract}


\section{Introduction}
\IEEEPARstart{L}{arge-scale} text-to-image retrieval systems encode image catalogs once into unit vectors and score stored items against incoming text queries by inner product. Re-encoding millions of gallery images---or retraining visual towers for backward compatibility~\cite{bct,crossbct,sabct}---incurs steep compute and operational churn. Updating \emph{only} the text query encoder~\cite{asymmetric} keeps precomputed image vectors valid by construction. Yet vector compatibility does not guarantee ranking safety: because every collection sharing the frozen index is ranked against the updated query encoder, one update can show illusory source gains while silently degrading other catalogs and losing top results.

Deploying a source-trained query update therefore poses one coupled decision: \emph{with image vectors frozen, how can we judge whether a query update is safe across shared collections, and how should we select its magnitude from source development data alone?} We evaluate updates against their reference encoders on identical queries and frozen image vectors via paired Recall@$k$ differences, termed \emph{adaptation gain}, full-catalog rank shifts, and depth-$k$ \emph{negative flips}---queries retrieved within rank $k$ before the update but missed afterward~\cite{pct}. Target catalogs never enter training, calibration, or hyperparameter selection; they are touched strictly during frozen post-hoc evaluation.
\begin{figure*}[t]
\centering
\includegraphics[width=0.725\textwidth]{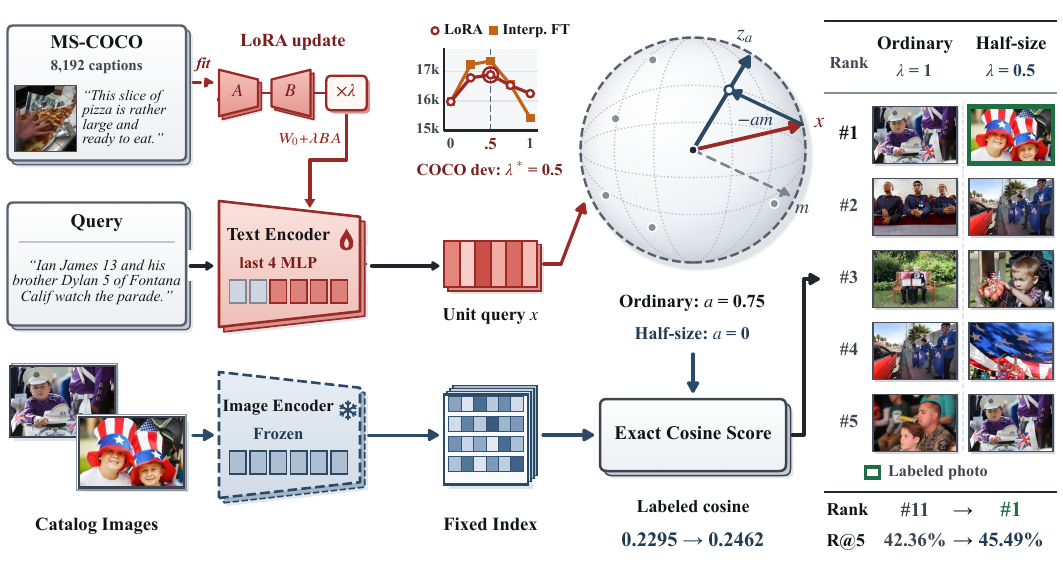}
\vspace{-6pt}
\caption{Overview of auditing and sizing a text query update over a frozen image index, illustrated with CLIP ViT-L/14. Left: LoRA $W_0+\lambda BA$ adapts the last four text MLP projections on MS-COCO~\cite{coco} while image vectors remain frozen; source development Recall@5 peaks at intermediate scale $\lambda^\ast=0.5$. Center: matched source-mean calibration $z_a=\unitvec(x-am)$ removes hubness bias, requiring $a^\ast=0.75$ at $\lambda=1$ whereas $\lambda^\ast=0.5$ absorbs centering at $a^\ast=0$. Right: on VisualNews~\cite{visualnews}, halving LoRA lifts full-catalog Recall@5 from 42.36\% to 45.49\% and promotes the ground-truth parade photo from rank $11$ to rank $1$.}
\label{fig:protocol}
\vspace{-2pt}
\end{figure*}

Standard practices leave three linked gaps across evaluation and control. First, naive source checks confound weight learning with centering: subtracting a fraction of the source query mean suppresses hubs without training~\cite{gap,allbutthetop}, inflating or flipping apparent gains unless calibration budgets match---and even matched source validation cannot certify out-of-domain safety~\cite{wiseft}. Second, cheap target proxies distort shallow recall: uniform distractor subsampling~\cite{sampledmetrics,samplingtopk} and coarse Inverted File with Product Quantization (IVF-PQ)~\cite{pq} thin shallow distractors and shift Recall@$k$ toward deeper ranks, shrinking losses on one catalog while inflating them on another. Faithful auditing instead requires full search, high-recall Hierarchical Navigable Small World (HNSW) graphs~\cite{hnsw}, or candidate pools from the prior encoder. Third, compatible gallery training re-encodes visual features, unscaled $\lambda=1$ Low-Rank Adaptation (LoRA)~\cite{lora}---our \emph{ordinary update}---overshoots out-of-domain margins, and two-pass query ensembles double inference latency; observing that moderate updates absorb centering into weights without target drift motivates single-pass source-only sizing.

Overviewed in Fig.~\ref{fig:protocol}, our evaluation spans three random seeds on four dual encoders---CLIP ViT-L/14 and ViT-B/16~\cite{clip}, SigLIP~2 So400m/14~\cite{siglip2}, and the Multimodal Large Language Model (MLLM) retriever GME-Qwen2-VL-2B-Instruct~\cite{gme}, or \emph{GME-2B}---fitted on MS-COCO~\cite{coco,uniir} and audited on held-out COCO and full Fashion200K~\cite{fashion,uniir}, VisualNews~\cite{visualnews,uniir}, and RSICD~\cite{rsicd}:
\begin{enumerate}[leftmargin=*, label=\arabic*), itemsep=0.5pt, topsep=1pt]
\item Matching source-mean calibration---or applying our closed-form single-pass \emph{self-calibration}---separates weight learning from hubness suppression in Sections~\ref{sec:queries} and~\ref{sec:source}: on 6,662 held-out COCO queries, unmodified-encoder calibration explains 42\%--144\% of apparent Recall@5 gains and turns SigLIP~2 negative, whereas matched calibration reverses negative uncalibrated CLIP changes.
\item Paired full-catalog, index, and human audits in Sections~\ref{sec:transfer} and~\ref{sec:efficiency} show source validation cannot certify shared-index safety: ordinary updates lose 2.06--2.41 Recall@5 points on VisualNews---including SigLIP~2 despite zero COCO gain, a drop masked by IVF-PQ relative to HNSW---while Fashion200K sign tests and a 154-pair blinded rank-one audit separate drift from missing labels.
\item Extending sampling laws~\cite{sampledmetrics,samplingtopk} to multi-positive updates in Proposition~\ref{prop:depth}, Section~\ref{sec:depthres} proves uniform subsampling at rate $f$ probes depth $k/f$, explaining catalog-dependent bias, non-invertibility below $1/f$, and disjoint flipped queries; by Corollary~\ref{cor:pool}, \emph{calibrated-original pooling} guarantees a one-sided upward bound on paired recall changes and recovers exact full-catalog Recall@1--10 for moderate updates at $<0.4\%$ catalog cost.
\item Selecting LoRA scaling, text-tower interpolation, and distillation weights solely on COCO development data in Sections~\ref{sec:size} and~\ref{sec:efficiency} curbs cross-catalog overshoot at single-pass latency across all three seeds: scaling beats early stopping on source recall while curbing or reversing target losses, interpolation adds $+6.36$ COCO points, and $\beta=1$ distillation caps negative flips below 0.6\%.
\end{enumerate}

\section{Related Work}\label{sec:related}

\noindent\textbf{Compatible retrieval upgrades and regression.}
Upgrading a visual encoder invalidates stored gallery vectors unless new features align via backward-compatible training~\cite{bct}, cross-modal alignment~\cite{crossbct}, or self-adapting constraints~\cite{sabct}. Asymmetric learning pairs distinct query and gallery towers~\cite{asymmetric}, and positive-congruent training (PCT) distills from the old model to curb in-domain negative flips~\cite{pct}. Unlike gallery-retraining or single-domain settings, freezing image vectors across shared catalogs guarantees vector compatibility automatically, leaving silent cross-catalog ranking regression as the core risk.

\parhead{Modality offsets, hubness, and baseline calibration.}
Vision--language embeddings exhibit modality mean offsets~\cite{gap}, and removing mean or principal directions improves features without training~\cite{allbutthetop}. High-dimensional hubness~\cite{hubs} is mitigated at test time via Nearest Neighbor Normalization (NNN)~\cite{nnn} using target-gallery neighbor tables. Prior work treats centering as static post-processing rather than an update-evaluation confounder: since fine-tuning shifts query means, uncalibrated baselines mistake zero-cost centering for weight learning. We match calibration budgets using source queries alone and derive label-free single-pass self-calibration.

\parhead{Sampled evaluation, pooling, and indexing fidelity.}
Sampled distractors can invert recommendation rankings~\cite{sampledmetrics}, and Li et al.~\cite{samplingtopk} map single-positive sampled top-$k$ recall to a deeper cutoff. Cross-modal benchmarks span compact COCO 1K/5K splits~\cite{karpathy} and large M-BEIR catalogs~\cite{uniir} despite missing positives~\cite{falseneg_tmm}, whereas classical pooling merges diverse runs~\cite{buckley} and production indexes rely on HNSW~\cite{hnsw} or IVF-PQ~\cite{pq}. Because updates shift shallow and deep ranks unevenly across multi-positive catalogs, uniform subsampling and coarse IVF-PQ distort gains in opposite directions; we generalize the hypergeometric law and pool solely from the calibrated original with a one-sided bound.

\parhead{Robust multimodal adaptation and update sizing.}
Fine-tuning vision--language models often degrades out-of-distribution accuracy, motivating weight-space ensembling (WiSE-FT)~\cite{wiseft} and LoRA~\cite{lora}, alongside dynamic contrastive distillation~\cite{dcd}, parameter-efficient video retrieval~\cite{bian2026}, and universal MLLM retrievers~\cite{uniir,gme}. Adapting image towers invalidates a frozen index, and two-pass ensembles require two query passes; we instead control query-only overshoot in one pass via source-selected scaling, interpolation, and distillation.

\section{Framework: Calibration, Reduced Galleries, and Sizing}\label{sec:queries}
Given a frozen catalog $G$ of precomputed unit image vectors $\{g_i\}_{i\in G}\subset\mathbb{R}^d$, a query-only update modifies only the text encoder while leaving the image encoder and $\{g_i\}$ untouched. Offline, we train query weights on source pairs, merge scaled adapters $W_0+\lambda BA$, and estimate the unit query mean $m\in\mathbb{R}^d$ and centering scalar $a^\ast$ on source development captions without target access. Online, a query $q$ such as the parade caption in Fig.~\ref{fig:protocol} takes one text-encoder pass to form unit vector $x\in\mathbb{R}^d$, applies $z_{a^\ast}=\unitvec(x-a^\ast m)$ with $\unitvec(v)=v/\lVert v\rVert_2$ and $z_0=x$, and ranks $\{g_i\}$ by $s_i=g_i^\top z_{a^\ast}$. Sections~\ref{sec:calib-method} and~\ref{sec:self-calib} formalize matched and single-pass calibration, Section~\ref{sec:depth} analyzes reduced-gallery auditing, and Section~\ref{sec:methods} defines source-only sizing.

\subsection{Matched-Budget Calibrated Queries}\label{sec:calib-method}
Let $m \in \mathbb{R}^d$ be the mean of unit source development query vectors from a given encoder. For $a \ge 0$, the calibrated query and gallery score are
\begin{equation}
 z_a=\unitvec(x-a m), \qquad s_i(a)=g_i^\top z_a,
 \label{eq:mean}
\end{equation}
with native query $a=0$ and full centering $a=1$. Since $\lVert x-am\rVert_2^{-1}>0$ is shared across gallery items for fixed $(x,a)$, images $i$ and $j$ are ordered solely by the sign of
\begin{equation}
 (g_i-g_j)^\top (x-am) = \bigl(g_i^\top x - a\,g_i^\top m\bigr) - \bigl(g_j^\top x - a\,g_j^\top m\bigr).
 \label{eq:pair}
\end{equation}
Subtracting $am$ thus imposes a query-independent hubness penalty $-a\,(g_i^\top m)$ without target statistics, preserving order among images with equal projection onto $m$. Re-estimating $m$ and $a^\ast$ per encoder matches centering budgets.

\subsection{One-Pass Self-Calibration vs.\ Two-Pass Ensembling}\label{sec:self-calib}
For original and updated unit queries $x_0,x$ with source means $m_0,m$ and $c=\unitvec(x_0-m_0)$, \emph{equal-weight two-pass fusion} $\unitvec(c+x)$ or a weighted \emph{output ensemble} $\unitvec(wc+(1-w)x)$ runs both encoders per query. For $x\neq m$, replacing $c$ with $\unitvec(x-m)$ gives single-pass \emph{self-calibration}:
\begin{align}
 \unitvec\!\left(x+\unitvec(x-m)\right)
 &=\unitvec\!\left(x-a(x)m\right),\nonumber\\
 a(x)&=\frac{1}{1+\lVert x-m\rVert_2}.
 \label{eq:self}
\end{align}
Multiplying $x+\unitvec(x-m)$ inside $\unitvec(\cdot)$ by $\lVert x-m\rVert_2/(1+\lVert x-m\rVert_2)>0$ yields (\ref{eq:self}). Since $\lVert x\rVert_2=1$ and $\lVert m\rVert_2\le 1$, $a(x)\in[1/3,1)$ strengthens centering near $m$ without grid search or a second pass, though strongly anisotropic encoders with $a^\ast\ge 0.75$ prefer dev-selected $a^\ast$.

\subsection{Reduced-Gallery Auditing and Reference Pooling}\label{sec:depth}
Extending single-positive laws~\cite{sampledmetrics,samplingtopk} to multi-positive catalogs, consider a \emph{positive-preserving} gallery of size $N=P+n$ keeping all $P\ge 1$ positives of a query plus $n$ of the $M=|G|-P$ non-relevant images at rate $f=n/M$. Let the best positive sit at full-catalog rank $r$, outranked by a set $S$ of $r-1$ distractors assuming strict score order.

\begin{proposition}\label{prop:depth}
Under uniform sampling without replacement of $n$ non-relevant images from $M$, the count $X$ of sampled distractors outranking the best positive follows $\mathrm{Hypergeometric}(M,r-1,n)$, giving reduced-gallery top-$k$ hit probability
\begin{equation}
 H_k(r)=\Pr(X\le k-1),
 \label{eq:hit}
\end{equation}
with $H_k(r)=1$ for $r\le k$ and $H_k(r)$ non-increasing in $r$.
\end{proposition}
\vspace{-3pt}
\begin{proof}
Removing candidates preserves relative order among kept images while retaining every positive, so the best positive has reduced-gallery rank $1+X$, where $X$ counts kept items in $S$. Under uniform sampling without replacement of $n$ from $M$, $X\sim\mathrm{Hypergeometric}(M,r-1,n)$, giving $H_k(r)=\Pr(X\le k-1)$, $H_k(r)=1$ for $r\le k$ since $X\le r-1\le k-1$, and $H_k(r)$ non-increasing in $r$ by stochastic monotonicity in $r-1$.
\end{proof}
\vspace{-2pt}

Proposition~\ref{prop:depth} governs sampled update audits in three ways. First, averaging $H_k(r_q^{\mathrm{new}})-H_k(r_q^{\mathrm{ref}})$ over queries gives the exact expected reduced-gallery gain from full ranks alone. Second, for small $f$, $X\approx\mathrm{Poisson}((r-1)f)$ shifts the transition of $H_k(r)$ to full depth $k/f$: on 5,000-image Fashion200K with $f\approx 1/40$, $5/f\approx 202$, and median two positives, $H_5(r)>0.9$ up to rank 100, $H_5(189)\approx 0.5$, and $H_5(r)<0.1$ past 321, whereas on 5,000-image VisualNews, $f\approx 1/108$ probes $5/f\approx 542$. Unlike static comparisons with uniform rank gaps~\cite{samplingtopk}, updates shift shallow and deep ranks unevenly, so probing $k/f$ can shrink shallow losses or inflate deep drift across catalogs. Third, since $H_1(r)\approx e^{-(r-1)f}$, full ranks with $(r-1)f\ll 1$ collapse toward rank one, preventing single-draw inversion below $1/f$ and making sampled flips near $k/f$ disjoint from full-catalog flips.

Sharing one sampled distractor set across queries preserves marginal $H_k(r)$ but correlates hits via shared hubs, inflating variance; deterministic subsets break uniformity, yet every positive-preserving reduction satisfies a one-sided bound:

\begin{corollary}\label{cor:pool}
In any positive-preserving reduced gallery, each query's best-positive rank is at most its full-catalog rank $r$, so reduced-gallery Recall@$k$ upper-bounds full-catalog Recall@$k$ for every encoder, with equality at depth $k$ whenever the gallery retains that encoder's $k$ highest-scoring distractors.
\end{corollary}
\vspace{-3pt}
\begin{proof}
For kept distractor set $K$, the best positive's reduced-gallery rank is $1+\lvert S\cap K\rvert\le 1+\lvert S\rvert=r$, upper-bounding full-catalog Recall@$k$. If $r\le k$, both hit; if $r>k$, $S$ contains the encoder's $k$ top distractors, so keeping all $k$ in $K$ gives $\lvert S\cap K\rvert\ge k$ and both miss.
\end{proof}
\vspace{-2pt}

\emph{Calibrated-original pooling} retains each query's positives plus the top $n$ distractors of the calibrated original, giving exact original Recall@$k$ for $k\le n$ and upper-bounding updated Recall@$k$---hence bounding paired $\Delta\mathrm{Recall@}k$ one-sidedly from above, with exactness whenever the update's top $k$ distractors stay in the pool. Because services already compute and cache the original encoder's top-$n$ rankings once offline, every candidate update across $\lambda$ or $\beta$ sweeps scores only $P+n$ cached vectors per query without re-scanning $G$.

\subsection{Query-Side Updates and Source-Only Sizing}\label{sec:methods}
Our default \emph{ordinary update} inserts rank-eight LoRA $\Delta W=BA$ into the last four text feed-forward output projections while freezing all other weights and $\{g_i\}$. For training query $q$ with unit vector $x$, positives $\mathcal{P}$, and negatives $\mathcal{D}^-$ comprising 16 hard items from the native original and 8 uniform items, we minimize at $\tau=0.05$:
\begin{equation}
 L_{\mathrm{rank}}(q) = -\log \frac{\sum_{i \in \mathcal{P}} \exp\!\left(g_i^\top x / \tau\right)}{\sum_{i \in \mathcal{P}\cup\mathcal{D}^-} \exp\!\left(g_i^\top x / \tau\right)}.
 \label{eq:rankloss}
\end{equation}
To curb cross-catalog overshoot under (\ref{eq:rankloss}) in one pass without target data, \emph{scaled LoRA} merges $W_0+\lambda BA$ for $\lambda\in[0,1]$ between the $\lambda=0$ original and $\lambda=1$ ordinary adapters; \emph{text-tower interpolation} fine-tunes all text weights $\theta_{\mathrm{ft}}$ under (\ref{eq:rankloss}) and merges $\theta_0+\lambda(\theta_{\mathrm{ft}}-\theta_0)$~\cite{wiseft}; and \emph{positive-congruent distillation} adds a Kullback--Leibler (KL) anchor to the calibrated original:
\begin{equation}
 L(q)=L_{\mathrm{rank}}(q)+\beta\,(1+\alpha h_q)\,\mathrm{KL}\!\left(p_{\mathrm{orig}}\,\Vert\,p_{\mathrm{new}}\right),
 \label{eq:distill}
\end{equation}
with temperature-$0.015$ softmax distributions $p_{\mathrm{orig}},p_{\mathrm{new}}$ over the union of $\mathcal{P}$ and the calibrated original's top 32 training images, indicator $h_q\in\{0,1\}$ for an original top-five training hit, and $\alpha=4$~\cite{pct}. Every candidate re-estimates $m$ and selects $a^\ast$, plus $\lambda^\ast$ or $\beta^\ast$, solely on source development Recall@5.

\section{Experimental Setup}\label{sec:evaluation}

To test fixed-index updates across diverse architectures and search domains, we pair four backbones spanning contrastive, sigmoid-dense, and universal-MLLM pretraining across 512--1,536 dimensions with an everyday-caption source domain and three heterogeneous target catalogs---sparse e-commerce, 542K-image news, and aerial imagery (Table~\ref{tab:setup}).

\begin{table*}[t]
\centering
\caption{Evaluated Dual-Encoder Backbones and Retrieval Collections. Within Each Backbone, All Query Variants Rank Identical Frozen Image Vectors Computed Once per Catalog.}\label{tab:setup}
\vspace{-3pt}
\footnotesize
\renewcommand{\arraystretch}{0.94}
\setlength{\tabcolsep}{0pt}
\begin{tabular*}{\textwidth}{@{\extracolsep{\fill}}llllll@{}}
\toprule
\multicolumn{6}{@{}l}{\textit{(a) Evaluated dual-encoder backbones}} \\
\midrule
Backbone & Short name & Image res. & Dim. & Adapted text modules & Pretraining regime \\
\midrule
OpenAI CLIP ViT-L/14~\cite{clip} & CLIP L/14 & $336\times 336$ & 768 & Last 4 \texttt{mlp.c\_proj} & Contrastive web image--text \\
OpenAI CLIP ViT-B/16~\cite{clip} & CLIP B/16 & $224\times 224$ & 512 & Last 4 \texttt{mlp.c\_proj} & Contrastive web image--text \\
SigLIP 2 So400m/14~\cite{siglip2} & SigLIP 2 & $384\times 384$ & 1,152 & Last 4 \texttt{mlp.fc2} & Sigmoid + dense captioning \\
GME-Qwen2-VL-2B-Instruct~\cite{gme} & GME-2B & native & 1,536 & Last 4 \texttt{mlp.down\_proj} & Universal MLLM retrieval \\
\bottomrule
\end{tabular*}

\vspace{2pt}
\begin{tabular*}{\textwidth}{@{\extracolsep{\fill}}llrrrl@{}}
\toprule
\multicolumn{6}{@{}l}{\textit{(b) Source and target retrieval collections}} \\
\midrule
Collection & Role / domain & Queries & Images & Pairs & Bootstrap unit \\
\midrule
MS-COCO (train / dev)~\cite{coco,uniir} & Source fitting / selection & 8,192 / 24,608 & 5,960 / 5,000 & 8{,}400 / 24{,}688 & --- \\
MS-COCO (held out)~\cite{coco,uniir} & Disjoint source eval. & 6,662 & 5,000 & 6,662 & Image cluster \\
Fashion200K~\cite{fashion,uniir} & Target: e-commerce & 1,719 & 201,824 & 4,847 & Query \\
VisualNews~\cite{visualnews,uniir} & Target: news captions & 19,995 & 542,246 & 20,000 & Query \\
RSICD (test)~\cite{rsicd} & Target: remote sensing & 5,465 & 1,093 & 5,465 & Image cluster \\
\bottomrule
\end{tabular*}
\vspace{-2pt}
\end{table*}

\subsection{Backbones, Disjoint Source Splits, and Source-Only Fitting}
\textbf{Backbones and frozen indexes.} We evaluate \mbox{OpenAI} CLIP~ViT-L/14 and ViT-B/16~\cite{clip} using native preprocessing, SigLIP~2 So400m/14~\cite{siglip2} (revision \texttt{e8e48729}) using model-card preprocessing, and GME-2B~\cite{gme} (revision \texttt{9cfa6413}) using its query retrieval instruction and native visual encoding. Within each backbone, every query variant ranks identical precomputed unit image vectors per catalog.

\textbf{Anti-leakage source splits.} Source fitting and calibration use M-BEIR MS-COCO~\cite{coco,uniir} in Table~\ref{tab:setup}, retaining all labeled positives per development query. To form a strictly disjoint held-out source split, we extract unused single-positive captions from the first four training shards, deduplicate normalized texts, exclude every caption, query ID, image ID, and image content hash appearing in train, dev, or test, and take the first 5,000 eligible images in seeded hash order, yielding 6,662 captions. We also score the 25,010-caption Karpathy 5K split~\cite{karpathy} and its five 1K folds, image-disjoint from dev.

\textbf{Update training.} Hard negatives are mined per backbone from native original training similarities and fixed across seeds 42--44. The ordinary update inserts rank-eight LoRA---with scaling factor $8$, unit scaling ratio, zero dropout, Kaiming-uniform $A$, and zero-initialized $B$ so $\Delta W=BA=0$ initially---into the last four text MLP projections in Table~\ref{tab:setup}, adapting only GME-2B's text tower. Training minimizes (\ref{eq:rankloss}) with 16 hard and 8 uniform negatives at $\tau=0.05$ for two epochs or 512 steps via AdamW at constant learning rate $10^{-4}$ without warmup or decay, weight decay $0.01$, batch size 32, and gradient clip $1.0$. Backbone forwards run in native FP16 for CLIP and GME-2B and FP32 for SigLIP~2; LoRA residuals and $L_2$ normalization run in FP32. Full CLIP~L/14 and B/16 text-tower fine-tuning uses learning rate $10^{-5}$, and distillation (\ref{eq:distill}) uses temperature $0.015$ with $\beta=1$ across backbones and $\beta\in\{0.5,2\}$ additionally swept on both CLIP models.

\textbf{Source-only selection.} Each encoder estimates its source query mean $m$ on the 24,608 COCO development captions and selects $a^\ast$ maximizing development Recall@5 over the 14-point grid $0,$ $0.25,$ $0.40,$ $0.50,$ $0.60,$ $0.75,$ $0.90,$ $0.95,$ $0.975,$ $0.99,$ $1,$ $1.01,$ $1.025,$ $1.05$, breaking ties downward. Scaling and interpolation sweep $\lambda\in\{0.25,0.5,0.75,1\}$, re-estimating $m$ and $a^\ast$ per candidate on COCO development Recall@5; two-pass output ensembling $\unitvec(wc+(1-w)x)$ sweeps $w\in\{0.25,0.5,0.75\}$ without outer re-centering or target data.

\begin{table*}[t]
\centering
\caption{Held-Out MS-COCO Recall@5 (\%) and Paired Adaptation Gain Over the Calibrated Original in Percentage Points With 95\% Intervals. Calibrated Variants Select $a^\ast$ on Development Data, ``native'' and ``direct'' Use $a=0$, and ``two-pass'' Uses Equal-Weight $\unitvec(c+x)$.}\label{tab:source}
\vspace{-3pt}
\footnotesize
\renewcommand{\arraystretch}{0.94}
\setlength{\tabcolsep}{0pt}
\begin{tabular*}{\textwidth}{@{\extracolsep{\fill}}lrrrrrrll@{}}
\toprule
 & \multicolumn{2}{c}{Original R@5 (\%)} & \multicolumn{4}{c}{Ordinary update R@5 (\%)} & \multicolumn{2}{c}{Change, cal.\ (pts)} \\
\cmidrule(lr){2-3}\cmidrule(lr){4-7}\cmidrule(l){8-9}
Backbone & native & calibrated & direct & calibrated & self-cal. & two-pass & Recall@5 & Recall@1 \\
\midrule
CLIP L/14 & 63.19 & 65.51 & 59.92 & 67.65 & 66.78 & 66.95 & $+2.15$ [$+1.28$, $+3.03$] & $+0.15$ [$-0.80$, $+1.08$] \\
CLIP B/16 & 59.34 & 61.80 & 53.68 & 63.12 & 61.51 & 62.20 & $+1.32$ [$+0.54$, $+2.10$] & $-0.93$ [$-1.75$, $-0.09$] \\
SigLIP 2 & 80.98 & 81.72 & 81.46 & 81.49 & 81.42 & 81.34 & $-0.23$ [$-0.85$, $+0.40$] & $-1.02$ [$-1.86$, $-0.18$] \\
GME-2B & 72.41 & 73.76 & 74.48 & 75.62 & 75.65 & 75.89 & $+1.86$ [$+1.24$, $+2.49$] & $+2.13$ [$+1.49$, $+2.80$] \\
\bottomrule
\end{tabular*}
\vspace{-2pt}
\end{table*}

\begin{figure*}[t]
\centering
\includegraphics[width=0.685\textwidth]{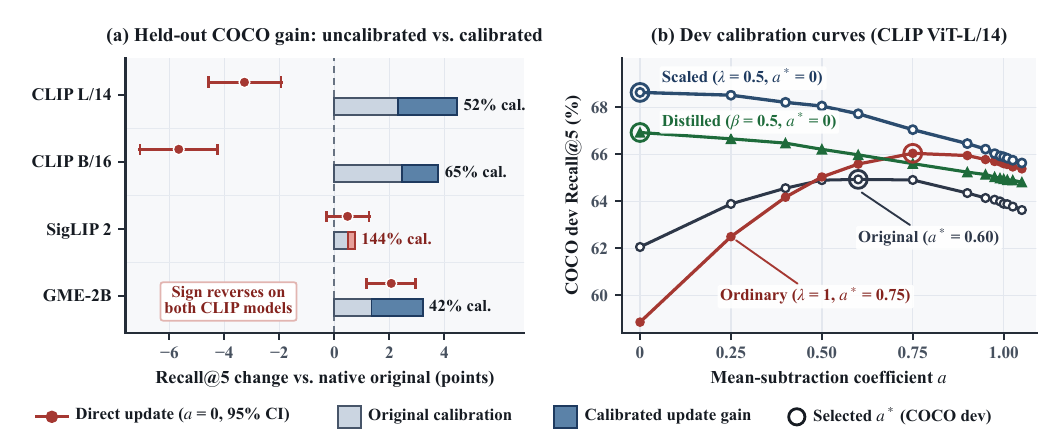}
\vspace{-6pt}
\caption{Source-mean calibration on MS-COCO. (a) Held-out Recall@5 changes relative to $a=0$ native originals: direct updates turn negative on both CLIP models, whereas stacked bars decompose naive calibrated totals into zero-cost centering of the frozen encoder in light blue and matched adaptation gain in dark blue. (b) CLIP ViT-L/14 development Recall@5 across centering weight $a$, with selected $a^\ast$ circled: native and $\lambda=1$ ordinary encoders require centering, whereas $\lambda^\ast=0.5$ scaled and $\beta^\ast=0.5$ distilled updates peak at $a^\ast=0$.}
\label{fig:calibration}
\vspace{-2pt}
\end{figure*}

\subsection{Target Auditing, Reduced Galleries, Serving, and Statistics}
\textbf{Full-catalog and reduced-gallery protocols.} Full target catalogs---M-BEIR task~0 Fashion200K and VisualNews~\cite{fashion,visualnews,uniir}, plus RSICD test~\cite{rsicd}---are ranked by exact FP32 inner product with TF32 disabled and gallery-order tie-breaking; any labeled positive within rank $k$ counts as a top-$k$ hit. On Fashion200K and VisualNews, we evaluate \emph{uniform} positive-preserving galleries at $N=P+n\in\{1\text{k},2\text{k},5\text{k},10\text{k},20\text{k},50\text{k},100\text{k}\}$ using 20 draws up to 20k and 5 draws at 50k--100k. We also score two deterministic 5,000-image Fashion200K panels---\emph{Query 5k} from one seeded SHA-256 ordering and \emph{Shared 5k} combining all 4,847 test positives with 153 distractors, whereas VisualNews's 20,000 distinct positives preclude a 5,000-image shared panel---while 20 shared full-catalog permutations vs.\ 20 independent 5k draws measure sharing variance under preserved marginal $H_k(r)$. \emph{Pooled} galleries retain each query's positives plus top distractors from (i) the backbone's calibrated original at 500--5,000 images, (ii) one external, or ``held-out,'' uncalibrated backbone---CLIP~B/16 for L/14 and SigLIP~2, and L/14 for B/16---or (iii) a round-robin merge of two external backbones. On MS-COCO, (\ref{eq:hit}) predicts Karpathy 1K fold recalls from 5K ranks with $M=4{,}999$ and $n=999$. Single-draw inversion compares \emph{naive} recall, \emph{rank scaling} $1+(r_s-1)/f$ at sampled rank $r_s$, and an EM \emph{distribution} estimator over log-rank bins via (\ref{eq:hit}).

\textbf{Approximate indexing and serving benchmarks.} We rebuild Fashion200K and VisualNews indexes in CPU FAISS 1.15.1 on 8 OpenMP threads using HNSW~\cite{hnsw} with $M_{\mathrm{HNSW}}=32$, construction breadth 40, and $\mathrm{efSearch}\in\{128,512\}$, alongside IVF-PQ~\cite{pq} with 512 and 1,024 lists on Fashion200K and VisualNews, 64 eight-bit sub-quantizers trained on 65,536 images, and 32 probed lists. End-to-end VisualNews GPU timing on a single NVIDIA GeForce RTX 5090 under PyTorch 2.8.0+cu128 spans tokenization, query encoding, calibration or fusion, exact FP32 scoring of all 542,246 preloaded GPU image vectors with TF32 disabled, and top-100 index transfer to CPU, reporting 128-query median latency after 8 warmups and throughput over 8 batches of 64 queries after 2 warmups.

\textbf{Paired metrics and statistical inference.} Adaptation gain is the mean per-query top-$k$ hit difference in percentage points, with 95\% intervals from 10,000 paired seed-42 bootstrap draws using image-cluster resampling on COCO and RSICD and query resampling on Fashion200K and VisualNews; Table~\ref{tab:seeds} reports three-seed spreads. We also report depth-$k$ negative flips and two-sided best-positive, or ``first-positive,'' rank sign tests, omitted on RSICD due to five-caption image clustering. Primary evaluations use M-BEIR revision \texttt{023f7cc5}; Supplementary Material \mbox{Section~S-I} logs the prespecified protocol timeline.

\section{Experimental Results}\label{sec:results}

Section~\ref{sec:source} separates source adaptation from zero-cost query centering, Section~\ref{sec:transfer} audits cross-catalog transfer over frozen indexes, Section~\ref{sec:size} evaluates single-pass source-selected sizing, Section~\ref{sec:depthres} contrasts sampled galleries with reference pooling, and Section~\ref{sec:efficiency} tests approximate indexing and serving fidelity. Single-run tables and figures report the primary prespecified seed under matched COCO-dev calibration $a^\ast$ with 95\% confidence intervals in brackets, while Table~\ref{tab:seeds} summarizes three-seed stability across all backbones.

\subsection{Matched Calibration and Source Gain}\label{sec:source}

Evaluating a query update without matched centering confounds weight learning with zero-cost hubness suppression, either inverting real gains or fabricating illusory ones in Table~\ref{tab:source} and Fig.~\ref{fig:calibration}a. Scored directly at $a=0$, ordinary LoRA appears regressive on both contrastive CLIP models, dropping held-out COCO Recall@5 by $3.27$ points [$-4.57$, $-1.94$] on CLIP~L/14 and $5.66$ [$-7.07$, $-4.26$] on CLIP~B/16 in Table~\ref{tab:source}, whereas matching $a^\ast$ on COCO development data reverses both into genuine gains of $+2.15$ and $+1.32$ points. Conversely, comparing a calibrated update against an $a=0$ native original credits fine-tuning for hubness suppression achievable without training: in Fig.~\ref{fig:calibration}a's light-blue bars, centering the frozen encoder alone explains 42\%--144\% of apparent Recall@5 gains---accounting for 144\% on SigLIP~2 and exposing its update as slightly negative at $-0.23$ points.

Once matched calibration removes global mean offsets via (\ref{eq:pair}), true source adaptation separates by pretraining regime in the last two columns of Table~\ref{tab:source}. Contrastive batch-softmax updates on CLIP push queries away from hard negatives partly by shifting the query cone mean, re-inducing anisotropy with $a^\ast\ge 0.75$ in Fig.~\ref{fig:calibration}b and lifting Recall@5 without improving Recall@1. Dense sigmoid-pretrained SigLIP~2, already tightly aligned on everyday captions at $a^\ast\le 0.40$, shows zero LoRA headroom. Only instruction-tuned GME-2B sharpens ranking at both cutoffs, gaining $+2.13$ Recall@1 and $+1.86$ Recall@5 points. Consistent with (\ref{eq:self}), label-free single-pass self-calibration matches dev-selected $a^\ast$ within 0.10 points on moderately anisotropic updated SigLIP~2 and GME-2B in columns 5--6 of Table~\ref{tab:source}, whereas strongly anisotropic CLIP updates require selected $a^\ast$.

\subsection{Cross-Collection Transfer Over the Frozen Index}\label{sec:transfer}

\begin{figure*}[t]
\centering
\includegraphics[width=0.685\textwidth]{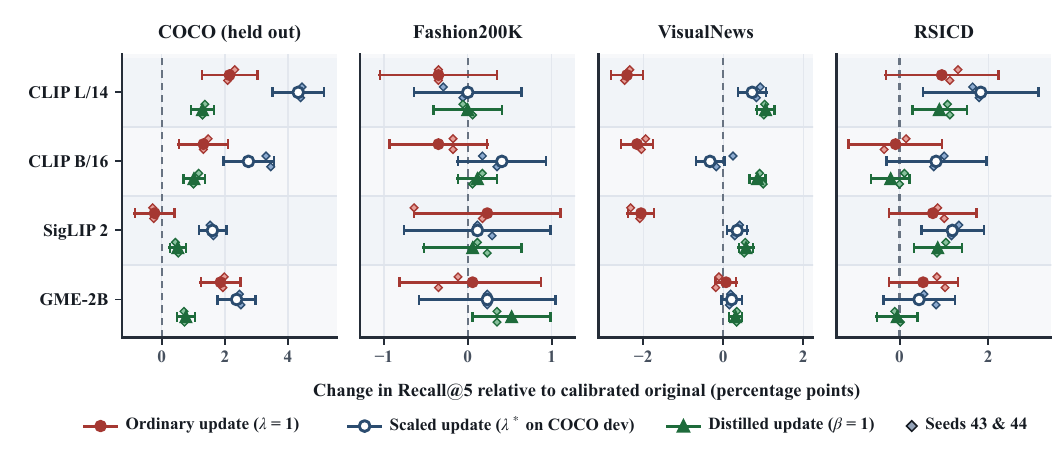}
\vspace{-6pt}
\caption{Cross-collection Recall@5 changes over matched calibrated originals across held-out MS-COCO and full target catalogs. Large markers with 95\% intervals compare unconstrained ordinary LoRA against source-selected scaled LoRA and fixed-weight distilled LoRA; small diamonds mark additional seeds.}
\label{fig:transfer}
\vspace{-2pt}
\end{figure*}

\begin{table*}[t]
\centering
\caption{Full-Catalog Transfer of the Ordinary Update: Calibrated Original Recall@5 (\%), Paired Percentage-Point Change With 95\% Interval, and Queries Whose First Labeled Positive Moves Down / Up.}\label{tab:transfer}
\vspace{-3pt}
\scriptsize
\renewcommand{\arraystretch}{0.94}
\setlength{\tabcolsep}{0pt}
\begin{tabular*}{\textwidth}{@{\extracolsep{\fill}}lrlrrlrrlr@{}}
\toprule
 & \multicolumn{3}{c}{Fashion200K (1,719)} & \multicolumn{3}{c}{VisualNews (19,995)} & \multicolumn{3}{c}{RSICD (5,465)} \\
\cmidrule(lr){2-4}\cmidrule(lr){5-7}\cmidrule(l){8-10}
Backbone & orig. & change & down/up & orig. & change & down/up & orig. & change & down/up \\
\midrule
CLIP L/14 & 5.29 & $-0.35$ [$-1.05$, $+0.35$] & 1,026/645 & 44.76 & $-2.41$ [$-2.80$, $-2.01$] & 8,408/6,112 & 19.84 & $+0.95$ [$-0.31$, $+2.23$] & 2,550/2,414 \\
CLIP B/16 & 2.79 & $-0.35$ [$-0.93$, $+0.23$] & 931/767 & 34.16 & $-2.16$ [$-2.55$, $-1.76$] & 9,229/6,934 & 17.91 & $-0.09$ [$-1.15$, $+0.95$] & 2,482/2,426 \\
SigLIP 2 & 28.50 & $+0.23$ [$-0.64$, $+1.11$] & 657/702 & 44.26 & $-2.06$ [$-2.39$, $-1.73$] & 8,671/5,126 & 30.06 & $+0.75$ [$-0.24$, $+1.74$] & 2,043/2,343 \\
GME-2B & 19.43 & $+0.06$ [$-0.81$, $+0.87$] & 830/663 & 39.60 & $+0.07$ [$-0.19$, $+0.33$] & 6,691/6,444 & 23.22 & $+0.53$ [$-0.24$, $+1.32$] & 1,768/2,461 \\
\bottomrule
\end{tabular*}
\vspace{-2pt}
\end{table*}

Matched in-domain validation still cannot certify shared-index safety: unconstrained query updates warp out-of-domain decision boundaries even when source recall stagnates, as shown by the red circles in Fig.~\ref{fig:transfer} and Table~\ref{tab:transfer}. Across 542K VisualNews images, ordinary updates lose 2.06--2.41 Recall@5 points on CLIP~L/14, CLIP~B/16, and SigLIP~2---1.94--2.47 across seeds in Table~\ref{tab:seeds}---skewing best-positive ranks sharply downward at $p<10^{-70}$ and dropping Recall@1 by 1.52--1.93 points, with CLIP~L/14 breaking 1,063 of 8,950 original top-five hits. Notably, SigLIP~2 loses $2.06$ VisualNews points despite zero COCO gain, showing that fitting terminal projections to everyday captions perturbs fine margins around named news entities and events. By contrast, GME-2B holds VisualNews Recall@5 flat at $+0.07$ while lifting Recall@1 by $+0.40$ [$+0.16$, $+0.65$], indicating that task instructions help isolate domain-specific query adaptation.

Apparent Recall@5 neutrality on Fashion200K and RSICD---where every interval in Table~\ref{tab:transfer} spans zero---hides two distinct confounders rather than ranking invariance. First, when baseline top-five recall is sparse, as on CLIP Fashion200K at 2.79\%--5.29\%, shallow hit counts lack power over global drift: sign tests in Table~\ref{tab:transfer} expose downward rank shifts on CLIP~L/14 at $p<10^{-19}$ alongside $-0.76$ [$-1.28$, $-0.29$] Recall@1 points, and on CLIP~B/16 and GME-2B at $p<10^{-4}$. Second, because e-commerce benchmarks label a single product ID among near-identical garments, flips conflate semantic errors with tie-breaks. Our blinded three-rater audit of 154 unlabeled rank-one pairs across 103 CLIP~L/14 queries in Supplementary Material \mbox{Section~S-IV}, \mbox{Table~XII}, and \mbox{Fig.~9} confirms symmetric missing positives: across all top-ten Loss, Gain, and sampled Unchanged strata, original and updated encoders surface 38 vs.\ 39 clear rank-one matches---34 vs.\ 39 unlabeled in \mbox{Table~XII} plus four labeled original hits---and return the identical top photo on over half of flipped queries. Audits must thus separate true semantic losses on VisualNews from tie-breaking under sparse Fashion200K labels.

\subsection{Controlling Update Size Without Target Labels}\label{sec:size}

\begin{table*}[t]
\centering
\caption{Effect of Update Size on CLIP ViT-L/14: COCO Development Top-Five Hits, Paired Recall@5 Changes Over the Calibrated Original With 95\% Intervals, and Source Depth-5 Negative Flips (NF). Boldface and $^\ast$ Mark COCO-Dev Selections; Supplementary Material \mbox{Table~VII} Lists Extended Ablations.}\label{tab:size}
\vspace{-3pt}
\footnotesize
\renewcommand{\arraystretch}{0.93}
\setlength{\tabcolsep}{0pt}
\begin{tabular*}{\textwidth}{@{\extracolsep{\fill}}llrlrrlr@{}}
\toprule
Update & Size & Dev.\ hits & COCO & NF & Fashion200K & VisualNews & RSICD \\
\midrule
Scaled LoRA & $\lambda=0.25$ & 16,788 & $+3.72$ [$+3.12$, $+4.33$] & 69 & $-0.17$ & $+1.62$ [$+1.32$, $+1.93$] & $+2.18$ \\
 & {\boldmath$\lambda=0.5^\ast$} & \textbf{16,891} & $\mathbf{+4.32}$ [$+3.51$, $+5.14$] & 216 & $0.00$ & $\mathbf{+0.73}$ [$+0.38$, $+1.08$] & $+1.83$ \\
 & $\lambda=0.75$ & 16,531 & $+3.03$ [$+2.20$, $+3.89$] & 293 & $-0.29$ & $-0.90$ [$-1.25$, $-0.54$] & $+1.26$ \\
 & $\lambda=1$ (ordinary) & 16,253 & $+2.15$ [$+1.28$, $+3.03$] & 330 & $-0.35$ & $-2.41$ [$-2.80$, $-2.01$] & $+0.95$ \\
\midrule
Interpolated & $\lambda=0.25$ & 17,235 & $+5.16$ [$+4.44$, $+5.91$] & 122 & $-0.12$ & $+1.93$ [$+1.60$, $+2.25$] & $+2.43$ \\
full tuning & {\boldmath$\lambda=0.5^\ast$} & \textbf{17,361} & $\mathbf{+6.36}$ [$+5.41$, $+7.31$] & 276 & $-0.06$ & $\mathbf{+1.07}$ [$+0.69$, $+1.45$] & $+2.36$ \\
 & $\lambda=0.75$ & 16,562 & $+2.58$ [$+1.51$, $+3.67$] & 507 & $-0.76$ & $-1.08$ [$-1.50$, $-0.65$] & $+1.61$ \\
 & $\lambda=1$ & 15,422 & $-1.91$ [$-3.05$, $-0.75$] & 758 & $-1.34$ & $-4.56$ [$-5.04$, $-4.07$] & $+0.82$ \\
\midrule
Distilled LoRA & {\boldmath$\beta=0.5^\ast$} & \textbf{16,471} & $\mathbf{+2.45}$ [$+2.01$, $+2.91$] & 32 & $-0.06$ & $\mathbf{+1.10}$ [$+0.86$, $+1.33$] & $+1.45$ \\
 & $\beta=1$ & 16,265 & $+1.29$ [$+0.93$, $+1.66$] & 28 & $0.00$ & $+1.06$ [$+0.84$, $+1.29$] & $+0.90$ \\
 & $\beta=2$ & 16,133 & $+0.81$ [$+0.52$, $+1.10$] & 22 & $+0.06$ & $+0.90$ [$+0.69$, $+1.11$] & $+0.73$ \\
\midrule
Training length & \textbf{64 steps$^\ast$} & \textbf{16,595} & $\mathbf{+2.91}$ [$+2.28$, $+3.53$] & 111 & $0.00$ & $\mathbf{+1.35}$ [$+1.08$, $+1.62$] & $+2.12$ \\
Output ensemble & {\boldmath$w=0.75^\ast$} & \textbf{16,222} & $\mathbf{+1.77}$ [$+1.04$, $+2.50$] & 219 & $-0.64$ & $\mathbf{-1.75}$ [$-2.06$, $-1.44$] & $+0.40$ \\
\bottomrule
\end{tabular*}
\vspace{-2pt}
\end{table*}

\begin{figure*}[t]
\centering
\includegraphics[width=0.685\textwidth]{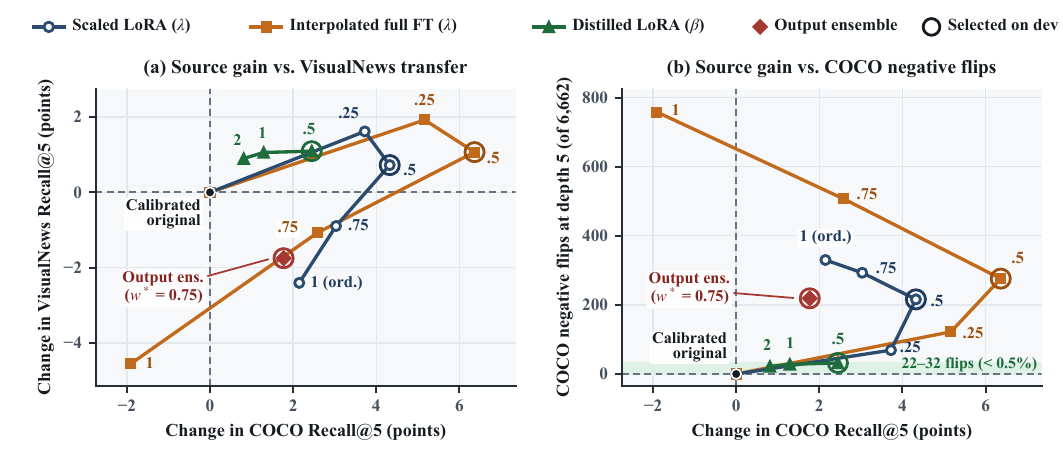}
\vspace{-6pt}
\caption{Update-size frontiers for CLIP ViT-L/14 over the calibrated original at $(0,0)$ across scaled LoRA, interpolated full tuning, distilled LoRA, and two-pass output ensembling, with source-dev selections circled: (a) held-out COCO gain vs.\ VisualNews transfer; (b) held-out COCO gain vs.\ depth-5 negative flips.}
\label{fig:update}
\vspace{-2pt}
\end{figure*}

Cross-catalog regressions stem primarily from radial update overshoot rather than an inherent source--target conflict: selecting update scale solely on COCO development data boosts source recall and simultaneously reverses target losses across the bold rows of Table~\ref{tab:size} and circled peaks of Fig.~\ref{fig:update}. Notably, the frontiers in Fig.~\ref{fig:update}a bend backward at $\lambda=1$ on \emph{both} axes, proving that default two-epoch training overshoots even the source generalization peak while amplifying target drift. Source-only sizing selects identical scales on every seed---$\lambda^\ast=0.5$ on CLIP and SigLIP~2, and $0.75$ on GME-2B---with three-seed spreads within 0.9 points in Fig.~\ref{fig:transfer} and Table~\ref{tab:seeds}.

The three single-pass controls occupy distinct Pareto regimes across recall ceiling, modularity, and flip safety in Fig.~\ref{fig:update} and Table~\ref{tab:seeds}.
First, \emph{post-hoc LoRA scaling} offers zero-storage modular control: on CLIP~L/14, halving LoRA to $\lambda^\ast=0.5$ doubles COCO gain from $+2.15$ to $+4.32$ points and lifts VisualNews Recall@5 by $+3.13$ points over ordinary LoRA---turning its $-2.41$-point drop into $+0.73$ over the calibrated original and recovering 672 of 1,063 broken hits, as shown qualitatively in Supplementary Material \mbox{Fig.~10}; scaling likewise flips SigLIP~2 VisualNews positive on all seeds.
Second, \emph{text-tower interpolation} achieves the highest recall ceiling when full text weights can be merged, lifting CLIP~L/14 COCO gain to $+6.36$ points and VisualNews to $+1.07$ at $\lambda^\ast=0.5$---and $+5.90$ and $+2.24$ on CLIP~B/16 at $\lambda^\ast=0.25$ in \mbox{Table~VII}---rescuing unconstrained $\lambda=1$ full tuning from $-4.56$-point VisualNews collapse.
Third, \emph{positive-congruent distillation} anchors local neighborhood probabilities rather than merely shrinking weight norm: in Fig.~\ref{fig:update}b and Table~\ref{tab:seeds}, $\beta^\ast=0.5$ and $\beta=1$ cut source depth-5 negative flips tenfold to $18$--$32$, below $0.6\%$ across all backbones and seeds, while resolving CLIP~B/16's VisualNews residual from $-0.09$ mean under scaling to $+0.92$ under $\beta=1$ distillation. By contrast, two-pass ensembling in Table~\ref{tab:size} trails every single-pass control while still losing $1.75$ VisualNews points.

\begin{table*}[t]
\centering
\caption{Multi-Seed Paired Percentage-Point Recall@5 Changes Over Calibrated Originals, Showing Three-Seed Mean and Min--Max Range in Parentheses. Source-Selected Hyperparameters Are Identical Across All Seeds; NF Gives Source Depth-5 Negative-Flip Range.}\label{tab:seeds}
\vspace{-3pt}
\scriptsize
\renewcommand{\arraystretch}{0.91}
\setlength{\tabcolsep}{0pt}
\begin{tabular*}{\textwidth}{@{\extracolsep{\fill}}llllllr@{}}
\toprule
Backbone & Update & COCO & Fashion200K & VisualNews & RSICD & NF \\
\midrule
CLIP L/14 & ordinary & $+2.18$ ($+2.09$, $+2.31$) & $-0.35$ ($-0.35$, $-0.35$) & $-2.40$ ($-2.47$, $-2.34$) & $+1.13$ ($+0.95$, $+1.32$) & 313--330 \\
 & scaled, $\lambda=0.5$ & $+4.39$ ($+4.32$, $+4.44$) & $-0.12$ ($-0.29$, $0.00$) & $+0.83$ ($+0.73$, $+0.93$) & $+1.76$ ($+1.65$, $+1.83$) & 193--216 \\
 & interpolated, $\lambda=0.5$ & $+6.27$ ($+5.97$, $+6.48$) & $-0.08$ ($-0.23$, $+0.06$) & $+1.16$ ($+1.07$, $+1.25$) & $+2.80$ ($+2.36$, $+3.22$) & 273--295 \\
 & distilled, $\beta=0.5$ & $+2.32$ ($+2.19$, $+2.45$) & $-0.06$ ($-0.17$, $+0.06$) & $+1.13$ ($+1.10$, $+1.19$) & $+1.68$ ($+1.45$, $+1.79$) & 32--39 \\
 & distilled, $\beta=1$ & $+1.32$ ($+1.29$, $+1.37$) & $0.00$ ($-0.06$, $+0.06$) & $+1.04$ ($+1.02$, $+1.06$) & $+1.04$ ($+0.90$, $+1.13$) & 24--28 \\
\midrule
CLIP B/16 & ordinary & $+1.37$ ($+1.32$, $+1.47$) & $-0.23$ ($-0.35$, $-0.17$) & $-2.05$ ($-2.16$, $-1.94$) & $-0.10$ ($-0.35$, $+0.15$) & 278--297 \\
 & scaled, $\lambda=0.5$ & $+3.17$ ($+2.75$, $+3.45$) & $+0.31$ ($+0.17$, $+0.41$) & $-0.09$ ($-0.33$, $+0.25$) & $+0.87$ ($+0.77$, $+1.01$) & 165--249 \\
 & distilled, $\beta=1$ & $+1.07$ ($+1.01$, $+1.17$) & $+0.12$ ($+0.06$, $+0.17$) & $+0.92$ ($+0.86$, $+1.00$) & $-0.03$ ($-0.20$, $+0.11$) & 25--28 \\
\midrule
SigLIP 2 & ordinary & $-0.26$ ($-0.29$, $-0.23$) & $-0.08$ ($-0.64$, $+0.23$) & $-2.15$ ($-2.32$, $-2.06$) & $+0.87$ ($+0.75$, $+1.01$) & 229--252 \\
 & scaled, $\lambda=0.5$ & $+1.59$ ($+1.53$, $+1.64$) & $+0.17$ ($+0.12$, $+0.29$) & $+0.35$ ($+0.29$, $+0.41$) & $+1.23$ ($+1.17$, $+1.34$) & 53--55 \\
 & distilled, $\beta=1$ & $+0.49$ ($+0.44$, $+0.53$) & $+0.14$ ($+0.06$, $+0.23$) & $+0.55$ ($+0.53$, $+0.57$) & $+0.91$ ($+0.84$, $+1.04$) & 21--26 \\
\midrule
GME-2B & ordinary & $+1.93$ ($+1.86$, $+1.98$) & $-0.14$ ($-0.35$, $+0.06$) & $-0.08$ ($-0.19$, $+0.07$) & $+0.80$ ($+0.53$, $+1.02$) & 147--174 \\
 & scaled, $\lambda=0.75$ & $+2.45$ ($+2.37$, $+2.51$) & $+0.23$ ($+0.23$, $+0.23$) & $+0.18$ ($+0.16$, $+0.21$) & $+0.60$ ($+0.44$, $+0.82$) & 121--146 \\
 & distilled, $\beta=1$ & $+0.73$ ($+0.71$, $+0.77$) & $+0.41$ ($+0.35$, $+0.52$) & $+0.33$ ($+0.31$, $+0.34$) & $-0.05$ ($-0.11$, $+0.02$) & 18--20 \\
\bottomrule
\end{tabular*}
\vspace{-2pt}
\end{table*}

\parhead{Decoupling update direction from step size.}
Why scale a converged adapter post hoc rather than stop training early? Although 64-step early stopping curbs overshoot relative to 512 steps in Table~\ref{tab:size}, halting after one-eighth of training exposes only a fraction of source captions and hard negatives, leaving a noisier direction. Across CLIP~L/14, SigLIP~2, and GME-2B in Table~\ref{tab:size} and \mbox{Table~VII}, source-selected $\lambda^\ast$ scaling beats \emph{every} checkpoint along 64--2,048 steps on COCO dev and held-out recall. More decisively, scaling the 512-step CLIP~L/14 adapter to $\lambda=0.25$ strictly dominates 64-step early stopping across \emph{every} column of Table~\ref{tab:size}---lifting COCO gain from $+2.91$ to $+3.72$ points and VisualNews from $+1.35$ to $+1.62$ while cutting flips from 111 to 69---without checkpoint sweeps. Full training estimates a cleaner direction; post-hoc scaling trims radial overshoot for free.

\parhead{Geometric centering absorption and structural scope.}
Calibration curves in Fig.~\ref{fig:calibration}b explain \emph{why} moderate updates transfer without target statistics: whereas $\lambda=1$ CLIP adapters re-induce cone anisotropy requiring $a^\ast=0.75$--$0.90$, $\lambda^\ast=0.5$ scaled adapters and all distilled models peak at $a^\ast=0$, and scaled GME-2B lowers $a^\ast$ from $0.95$ to $0.25$, absorbing hubness suppression directly into terminal weights. Structural scope and local anchoring are equally vital: adapting all text blocks instead of the last four loses 9.19--11.06 VisualNews points across ranks 4--32 in \mbox{Table~VII}, and while global scaling or interpolation leaves deep Fashion200K rank drift significant on CLIP~L/14 at $p\le 0.001$, KL distillation anchors top-32 rankings and eliminates that drift at $p=0.4$.

\begin{figure*}[t]
\centering
\includegraphics[width=0.685\textwidth]{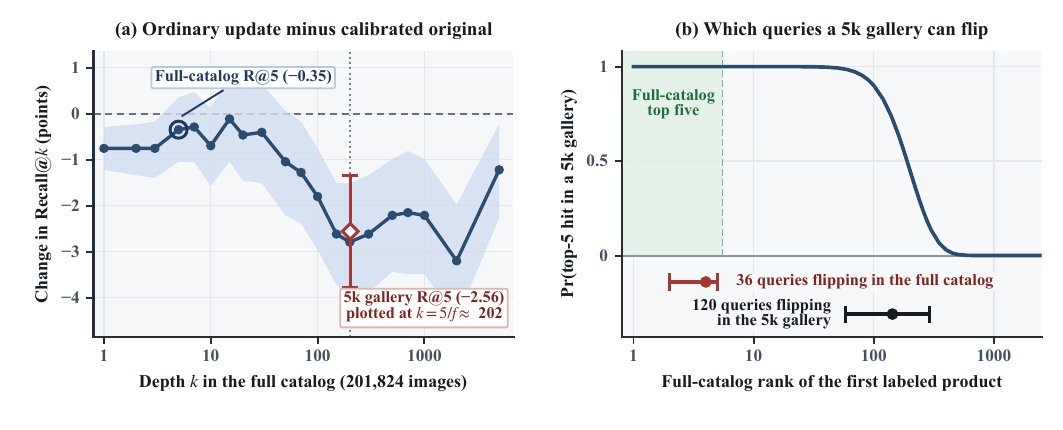}
\vspace{-6pt}
\caption{Full-catalog rank depth versus 5,000-image subsampling for CLIP ViT-L/14 on Fashion200K. (a) Full-catalog Recall@$k$ change with 95\% band and full Recall@5 circled, showing that 5k-gallery Recall@5---marked by the red diamond---probes deep rank $k=5/f\approx 202$. (b) Sampled top-five hit probability $H_5(r)$ from (\ref{eq:hit}), showing complete rank separation between the 36 true top-five flips and 120 sampled-gallery flips.}
\label{fig:depth}
\vspace{-2pt}
\end{figure*}

\begin{figure*}[t]
\centering
\includegraphics[width=0.685\textwidth]{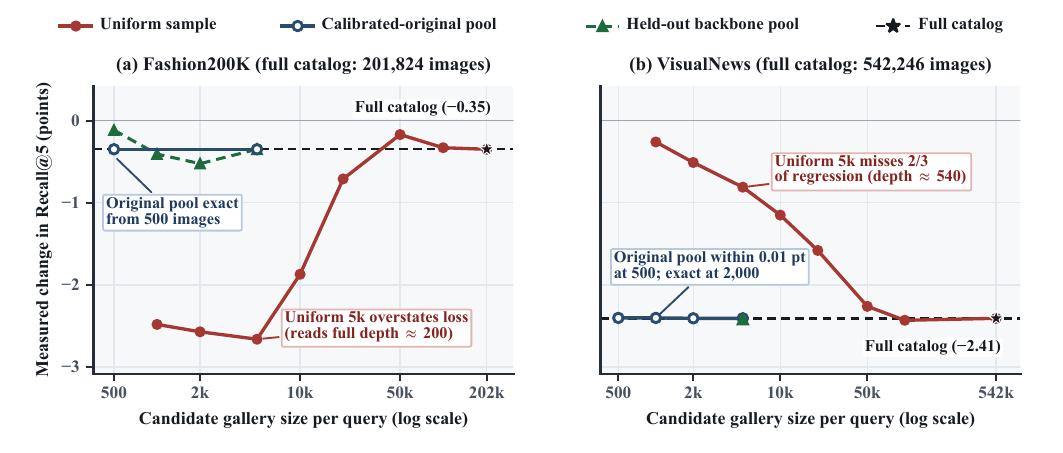}
\vspace{-6pt}
\caption{Measured Recall@5 change for ordinary CLIP ViT-L/14 across reduced gallery sizes on (a) Fashion200K and (b) VisualNews. Uniform subsampling distorts full-catalog effects in opposite directions across catalogs, whereas calibrated-original pooling---unlike cross-backbone pooling---matches full-catalog changes from 500 to 2,000 candidates per query.}
\label{fig:galleries}
\vspace{-2pt}
\end{figure*}

\subsection{Rank Depth, Disjoint Flips, and Reference Pooling}\label{sec:depthres}

\noindent\textbf{Why uniform sampling distorts updates in opposite directions.}
Uniform distractor subsampling fails as a deployment check because thinning distractors at rate $f$ shifts the probed cutoff from top-$k$ to full-catalog depth $k/f$, as proved in Proposition~\ref{prop:depth} and traced by the red curves in Fig.~\ref{fig:galleries}. Thus, 5,000-image sampling distorts Recall@5 changes in \emph{opposite, catalog-dependent directions} according to where positives sit.
On low-recall Fashion200K at $5.29\%$ full CLIP~L/14 Recall@5, most positives sit at deep ranks that drift downward by $1.16\times$ in Fig.~\ref{fig:depth}a. Probing $5/f\approx 202$ mistakes that $-2.79$-point full Recall@200 drift for a steep shallow collapse---reporting $-2.56$ points on both deterministic 5k panels and $-2.66$ across 20 uniform draws in Fig.~\ref{fig:galleries}a versus $-0.35$ on the full catalog, while falsely tying equal-weight two-pass fusion with ordinary LoRA despite a $0.35$-point full-catalog deficit. Worse, Fig.~\ref{fig:depth}b and Supplementary Material \mbox{Fig.~7} reveal \emph{zero overlap} in flips: Query~5k's 120 depth-5 flips span full ranks 58--290 with median 143, completely disjoint from the 36 true top-five flips.
Conversely, on high-recall VisualNews at $44.76\%$ Recall@5 and $5/f\approx 542$, regressions occur among tight top-of-page competitors; thinning them in Fig.~\ref{fig:galleries}b masks up to two-thirds of the loss across CLIP and SigLIP~2---shrinking CLIP~L/14's $-2.41$-point drop to $-0.81$ in \mbox{Table~IX}---just as 5K-to-1K Karpathy COCO subsampling compresses GME-2B's Recall@5 gain from $+0.80$ to $+0.24$.

\parhead{Non-invertibility of single draws and shared-panel variance.}
Post-hoc estimators cannot invert a sampled audit back to shallow recall. Although forward predictions from (\ref{eq:hit}) match empirical hits across seven uniform gallery sizes within $0.31\%$ on VisualNews in \mbox{Table~IX} and $0.61$ points on Karpathy COCO, inversion below depth $1/f$ is ill-posed: since ranks $r\ll 1/f$ collapse onto sampled rank one with $H_1(r)\approx e^{-(r-1)f}\approx 1$, one draw erases shallow ordering. On 5k Fashion200K where $1/f\approx 40$, naive and rank-scaled estimators severely overstate Recall@5, while EM deconvolution incurs $3.80$-point gain RMSE and recovers the gain sign in only 50\% of draws. Sharing one distractor sample across queries further correlates hits under hubness, leaving Fashion200K hit-count standard deviation unchanged on calibrated CLIP~L/14 at $8.5$ vs.\ $8.3$ but doubling it from $4.4$ to $9.2$ on hub-heavy Qwen3-VL-8B-Instruct~\cite{qwen} in \mbox{Section~S-III}.

\parhead{Exactness and conservative bound of reference pooling.}
Calibrated-original pooling removes depth distortion by caching each query's top-$n$ distractors from the deployed encoder, preserving the exact shallow competitive boundary in Fig.~\ref{fig:galleries}'s blue circles and \mbox{Table~X}. Because moderate updates reorder candidates locally, their new top-five competitors remain inside the pool: 500-image pools covering $0.25\%$ of Fashion200K and 2,000-image pools covering $0.37\%$ of VisualNews---already within one query at 500 images---recover \emph{exact} full-catalog Recall@1--10 across all backbones and sized variants. Pooling from an external backbone in Fig.~\ref{fig:galleries}'s green triangles misses encoder-specific hard negatives and inflates absolute recall, though 5,000-image cross-backbone pools still bound VisualNews gain error within $0.15$ points vs.\ $1.60$ under uniform 5k sampling. Even under extreme drift---uninterpolated full tuning and all-layer LoRA losing up to $11.06$ VisualNews points in \mbox{Table~VIII}---Corollary~\ref{cor:pool} guarantees non-negative bias that shrinks with pool size: 2,000-image pools capture $>98\%$ of that collapse within $+0.14$ points, acting as a fast, conservative rejection filter over top-$n$ rankings cached once from the deployed encoder without re-scanning the frozen index, turning multi-catalog scale sweeps into lightweight vector scoring.

\subsection{Approximate Indexing and Serving Efficiency}\label{sec:efficiency}
\begin{table}[t]
\centering
\caption{VisualNews Index Fidelity in Paired Percentage-Point $\Delta$R@5 Across Exact Search, HNSW at $\mathrm{efSearch}=512$, and IVF-PQ, Plus Single-GPU Exact-Search Serving Cost Across Three Model Scales; Extended Results in Supplementary Material \mbox{Table~XI}.}\label{tab:efficiency}
\vspace{-3pt}
\scriptsize
\renewcommand{\arraystretch}{0.95}
\setlength{\tabcolsep}{0pt}
\begin{tabular*}{\columnwidth}{@{\extracolsep{\fill}}lrrrrr@{}}
\toprule
 & \multicolumn{3}{c}{VisualNews $\Delta$R@5 (pts)} & \multicolumn{2}{c}{Serving (1-pass / 2-pass)} \\
\cmidrule(lr){2-4}\cmidrule(l){5-6}
Backbone & Exact & HNSW & IVF-PQ & Lat.\ (ms) & Batch-64 QPS \\
\midrule
CLIP L/14 & $-2.41$ & $-2.29$ & $-0.39$ & 5.1 / 7.4 & 4,035 / 2,829 \\
CLIP B/16 & $-2.16$ & $-2.13$ & $-1.01$ & --- & --- \\
SigLIP 2  & $-2.06$ & $-2.03$ & $-1.44$ & 8.4 / 14.5 & 806 / 422 \\
GME-2B    & $+0.07$ & $+0.05$ & $-0.01$ & 14.0 / 23.4 & 440 / 230 \\
\bottomrule
\end{tabular*}
\vspace{-3pt}
\end{table}
Production index choice follows the same shallow-competition principle in Table~\ref{tab:efficiency} and Supplementary Material \mbox{Section~S-II} and \mbox{Table~XI}. Coarse IVF-PQ~\cite{pq} blurs fine inner-product margins among top candidates---masking over 80\% of CLIP~L/14's VisualNews regression from $-2.41$ to $-0.39$ and half of CLIP~B/16's drop---whereas HNSW~\cite{hnsw} preserves local neighborhoods within $0.12$ Recall@5 points across all backbones at $\mathrm{efSearch}=512$ and $0.70$ at $\mathrm{efSearch}=128$. Online, scaling, interpolation, distillation, and self-calibration all merge into one pass; on an RTX~5090, two-pass fusion adds 45\%--73\% latency and cuts batch-64 throughput by 30\%--48\% for lower accuracy. Auditing on an index coarser than production thus conceals the very top-of-page losses users encounter, whereas offline weight merging delivers cross-catalog safety at zero runtime tax.

\section{Discussion and Decision Guidelines}\label{sec:discussion}

\subsection{Synthesis: From Vector Compatibility to Ranking Safety}
\noindent\textbf{Why naive fixed-index upgrades fail.}
Freezing gallery vectors $\{g_i\}$ guarantees algebraic vector compatibility automatically, yet \emph{ranking compatibility} across shared collections is governed by three coupled mechanisms. First, contrastive fine-tuning shifts the query cone mean $m$ alongside pairwise features, entangling genuine adaptation with the zero-cost hubness penalty $-a\,(g_i^\top m)$ in (\ref{eq:pair}); matched centering separates them, while moderate last-four-block sizing and distillation absorb hubness suppression directly into weights at $a^\ast=0$. Second, pretraining shapes cross-catalog vulnerability even after matched calibration: batch-contrastive CLIP overshoots in cone mean and out-of-domain margins, dense-sigmoid SigLIP~2 warps VisualNews boundaries despite zero source gain, and instruction-prefixed GME-2B best isolates domain shifts while sharpening top-one precision. Third, user-facing Recall@$k$ depends on fine margins among each query's hardest few dozen distractors. Uniform sampling under Proposition~\ref{prop:depth} and coarse IVF-PQ erase that shallow boundary by probing depth $k/f$ or quantized cells---magnifying deep drift on sparse catalogs while hiding shallow losses on high-recall ones---whereas high-recall HNSW and cached calibrated-original pooling under Corollary~\ref{cor:pool} preserve top-of-page competition with non-negative bias.

\parhead{Why auditing and sizing must be co-designed.}
Evaluation and control fail when treated separately. Without matched centering, source validation misranks candidate scales by rewarding raw cone shifts; without shallow-preserving pools or high-recall graphs, target checks either miss two-thirds of real news regressions or raise false alarms over deep e-commerce drift on disjoint queries; and without distinguishing global step-norm shrinkage from local KL anchoring, practitioners cannot separate peak recall from strict flip-rate guarantees. Source development recall further acts as a first-line safety gate against corrupted supervision: when CLIP~L/14 is trained on noisy single-SKU Fashion200K labels in Supplementary Material \mbox{Section~S-III}, unlabeled positives acting as false negatives halve dev hits from 1,627 to 832 and cause 3.37--10.04-point Recall@5 losses across all four catalogs, whereas source gating rejects that adapter immediately and $\beta=1$ distillation preserves recall across every catalog. Safe offline upgrades follow four rules:
\begin{enumerate}[leftmargin=*, label=\arabic*), itemsep=0.5pt, topsep=1pt]
  \item \emph{Match calibration and gate on source dev:} estimate $m$ and select $a^\ast$ identically for original and candidate encoders on source development data, rejecting regressive updates.
  \item \emph{Screen on cached pools, certify on high-recall indexes:} sweep scales on 500--2,000-image calibrated-original pools---enlarged under heavy drift---and certify via full search or $\mathrm{efSearch}=512$ HNSW rather than sampling or IVF-PQ.
  \item \emph{Separate rank drift from label noise:} pair Recall@1/5/10 and negative flips with full-catalog rank sign tests and top-one audits on sparsely labeled target catalogs.
  \item \emph{Match single-pass control to deployment constraints:} use text-tower interpolation for peak recall when full text weights are deployable, LoRA scaling for zero-storage modular serving, or $\beta=1$ distillation for $<0.6\%$ flip budgets and deep-rank stability.
\end{enumerate}

\subsection{Scope and Boundary Conditions}
Across three random seeds in Table~\ref{tab:seeds}, paired auditing and source-selected sizing hold consistently across all four dual encoders and four collections under four boundary conditions. First, source sizing assumes clean validation pairs: MS-COCO captions select stable scales across seeds, whereas sparse single-SKU Fashion200K supervision in \mbox{Section~S-III} collapses unconstrained updates, though source-dev gating rejects the corrupted adapter immediately and $\beta=1$ distillation preserves recall across all four catalogs. Second, post-hoc LoRA scaling reverses VisualNews losses on CLIP~L/14 and SigLIP~2 and lifts GME-2B, leaving only a small seed-dependent VisualNews residual on CLIP~B/16 and deep Fashion200K drift on CLIP~L/14; text-tower interpolation resolves the former, and local KL distillation eliminates both. Third, while adaptation splits are image-hash and caption disjoint, upstream pretraining exposure of public backbones is unobserved; evaluating every update paired against its own frozen checkpoint on identical queries and gallery vectors isolates the update's causal ranking shift. Fourth, single-SKU target catalogs omit valid positives and serving timings measure single-GPU latency rather than live clicks; pairing Recall@$k$ with rank sign tests and blinded rank-one audits in \mbox{Section~S-IV} and \mbox{Table~XII} separates true drift from symmetric missing positives without full relabeling, while single-pass weight merging leaves online vector dimension and index lookup unchanged.

\section{Conclusion}\label{sec:conclusion}
Freezing gallery embeddings avoids costly re-indexing, but safe query-encoder upgrades require moving beyond algebraic vector compatibility to ranking-competition preservation and source-only magnitude control. Naive source checks confound weight learning with zero-cost query centering, while uniform distractor sampling and coarse quantization distort shallow recall in opposite, catalog-dependent directions governed by our multi-positive hypergeometric law; caching top distractors from the calibrated original instead delivers an exact or provably conservative top-of-page audit at under $0.4\%$ catalog cost. Because cross-catalog regressions stem largely from radial overshoot, selecting single-pass LoRA scaling, text-tower interpolation, or positive-congruent distillation on source validation data alone lifts source recall while curbing silent target regressions and negative flips without target labels or extra online latency. More broadly, decoupling direction learning from deployment scale and auditing candidate encoders against cached competitive boundaries offers a lightweight template for continual query upgrades across multi-tenant image, video, and multimodal retrieval indexes.

\bibliographystyle{IEEEtran}
 \bibliography{references}

\end{document}

\bstctlcite{IEEEexample:BSTcontrol}

\title{Supplementary Material for ``Evaluating and Controlling Query-Encoder Updates for a Fixed Image Index''}

\author{Zijun~Long,~\IEEEmembership{Member,~IEEE,} Quan~Zhou,~\IEEEmembership{Senior~Member,~IEEE,}\\
Congwen~Liang, Yaoyu~Jiang, and~Mohammad~Shahidehpour,~\IEEEmembership{Life~Fellow,~IEEE}%
\thanks{Z.~Long, Q.~Zhou, and Y.~Jiang are with the College of Electrical and Information Engineering, Hunan University, Changsha 410082, China. C.~Liang is with the College of Finance and Statistics, Hunan University, Changsha 410082, China. M.~Shahidehpour is with the Department of Electrical and Computer Engineering, Illinois Institute of Technology, Chicago, IL, USA (e-mail: ms@illinoistech.edu). Corresponding author: Quan~Zhou (e-mail: zquan@hnu.edu.cn). Tables~VII--XII and Figs.~7--10 continue the main manuscript's numbering consecutively per IEEE TMM guidelines.}}

\markboth{IEEE TRANSACTIONS ON MULTIMEDIA --- SUPPLEMENTARY MATERIAL}%
{LONG \MakeLowercase{\textit{et al.}}: SUPPLEMENTARY MATERIAL}

\IEEEaftertitletext{\vspace{-24pt}}
\maketitle

\section{Prespecified Evaluation Timeline}\label{sec:s-timeline}

To separate prespecified evaluations from post-hoc analyses, we log the execution order of all experiments reported in the main paper and this supplement. Early Qwen3-VL-8B-Instruct runs accessed the 6,662-caption held-out COCO split, making \mbox{Section~S-III}'s Qwen source analysis retrospective. For CLIP~L/14, we froze the source protocol before scoring held-out COCO, locked both Fashion200K 5k panels before scoring either, and specified full-catalog evaluation before deriving Proposition~1 and running its rank-depth analysis on saved vectors without retraining or grid re-selection.

All remaining main experiments---CLIP~B/16, SigLIP~2, GME-2B, full VisualNews and RSICD catalogs, scaling, interpolation, and distillation, seven-size uniform galleries, and Karpathy COCO 1K/5K---were locked in a written protocol covering code, data hashes, and COCO-development-only selection before computing target scores; reference pooling generalized a hard-distractor gallery from that protocol, and repeated shared/independent orderings diagnosed Qwen3-VL's panel variance. Across seeds 43--44, multi-seed runs, remaining scaled VisualNews evaluations, and calibrated-original VisualNews pools were locked in a second written protocol before scoring; Table~\ref{tab:s-pool-stress} later evaluated saved CLIP~L/14 checkpoints against locked pools without retraining. The Fashion200K-source diagnostic in \mbox{Section~S-III} and blinded human relevance audit in \mbox{Section~S-IV} locked all splits, query selection, and blinding prior to scoring.

\begin{table*}[t]
\centering
\caption{Step-Count, Training-Size, LoRA Rank, Layer-Scope, and CLIP B/16 Sizing Ablations in Paired Recall@5 Percentage Points Over Matched Calibrated Originals; Boldface and $^\ast$ Mark COCO-Dev Selections.}\label{tab:s-ablation}
\scriptsize
\renewcommand{\arraystretch}{0.98}
\setlength{\tabcolsep}{0pt}
\begin{tabular*}{\textwidth}{@{\extracolsep{\fill}}lrrrrr@{\hspace{12pt}}lrrrrr@{}}
\toprule
CLIP L/14, SigLIP 2, \& B/16 ($\beta$) & Dev & COCO & F200K & VNews & RSICD & Rank, layers, GME-2B, \& B/16 ($\lambda$) & Dev & COCO & F200K & VNews & RSICD \\
\midrule
L/14, 64 steps & 16,595 & $+2.91$ & $0.00$ & $+1.35$ & $+2.12$ & L/14 r4, last 4 & 16,331 & $+2.45$ & $-0.47$ & $-1.92$ & $+1.21$ \\
L/14, 128 steps & 16,464 & $+2.70$ & $-0.29$ & $-0.27$ & $+2.23$ & L/14 r16, last 4 & 16,204 & $+1.85$ & $-0.23$ & $-3.20$ & $+0.90$ \\
L/14, 256 steps & 16,395 & $+2.43$ & $-0.52$ & $-1.49$ & $+1.68$ & L/14 r32, last 4 & 16,187 & $+1.40$ & $-0.41$ & $-3.34$ & $+1.24$ \\
L/14, 512 (ord.) & 16,253 & $+2.15$ & $-0.35$ & $-2.41$ & $+0.95$ & L/14 r4, all layers & 15,996 & $+0.93$ & $-1.75$ & $-10.60$ & $+1.30$ \\
L/14, 1,024 steps & 16,123 & $+1.29$ & $-0.17$ & $-3.76$ & $+1.06$ & L/14 r8, all layers & 15,998 & $+0.24$ & $-1.92$ & $-11.06$ & $+1.28$ \\
L/14, 2,048 steps & 15,955 & $+0.74$ & $-0.58$ & $-4.13$ & $+0.42$ & L/14 r16, all layers & 16,011 & $+0.08$ & $-1.86$ & $-10.55$ & $+1.24$ \\
\cmidrule(r{12pt}){1-6}
L/14, 1,024 caps. & 16,154 & $+1.67$ & $-0.41$ & $-3.38$ & $+0.90$ & L/14 r32, all layers & 16,046 & $+0.56$ & $-1.40$ & $-9.19$ & $+1.17$ \\
\cmidrule(l){7-12}
L/14, 4,096 caps. & 16,291 & $+2.30$ & $-0.41$ & $-2.53$ & $+1.12$ & GME-2B, 64 steps & 18,360 & $+1.34$ & $+0.29$ & $+0.77$ & $-0.46$ \\
L/14, 32,768 caps. & 16,025 & $+1.29$ & $-0.35$ & $-4.76$ & $+1.15$ & GME-2B, 512 (ord.) & 18,600 & $+1.86$ & $+0.06$ & $+0.07$ & $+0.53$ \\
\cmidrule(r{12pt}){1-6}
SigLIP 2, 64 steps & 19,843 & $+0.48$ & $+0.12$ & $+0.37$ & $+0.49$ & GME-2B, 2,048 steps & 18,361 & $+0.63$ & $+0.64$ & $+0.58$ & $+1.56$ \\
\cmidrule(l){7-12}
SigLIP 2, 512 (ord.) & 19,802 & $-0.23$ & $+0.23$ & $-2.06$ & $+0.75$ & \textbf{B/16 interp., $\boldsymbol{\lambda=0.25^\ast}$} & \textbf{16,580} & $\boldsymbol{+5.90}$ & $\boldsymbol{+0.29}$ & $\boldsymbol{+2.24}$ & $\boldsymbol{+2.63}$ \\
SigLIP 2, 2,048 steps & 19,856 & $-0.27$ & $-0.17$ & $-2.88$ & $+0.77$ & B/16 interp., $\lambda=0.5$ & 16,507 & $+5.19$ & $+0.12$ & $+0.40$ & $+2.36$ \\
\cmidrule(r{12pt}){1-6}
\textbf{B/16 distilled, $\boldsymbol{\beta=0.5^\ast}$} & \textbf{15,655} & $\boldsymbol{+1.53}$ & $\boldsymbol{+0.06}$ & $\boldsymbol{+1.07}$ & $\boldsymbol{+0.16}$ & B/16 interp., $\lambda=0.75$ & 15,530 & $+1.79$ & $-0.17$ & $-2.91$ & $+1.35$ \\
B/16 distilled, $\beta=1$ & 15,490 & $+1.02$ & $+0.12$ & $+0.86$ & $-0.20$ & B/16 full FT, $\lambda=1$ & 14,371 & $-2.76$ & $-0.70$ & $-6.53$ & $-0.71$ \\
B/16 distilled, $\beta=2$ & 15,380 & $+0.77$ & $+0.17$ & $+0.81$ & $+0.04$ & & & & & & \\
\bottomrule
\end{tabular*}
\end{table*}

\section{Extended Ablations, Pooling Stress Test, and Serving}\label{sec:s-ablations}

\begin{figure*}[t]
\centering \includegraphics[width=0.72\textwidth]
{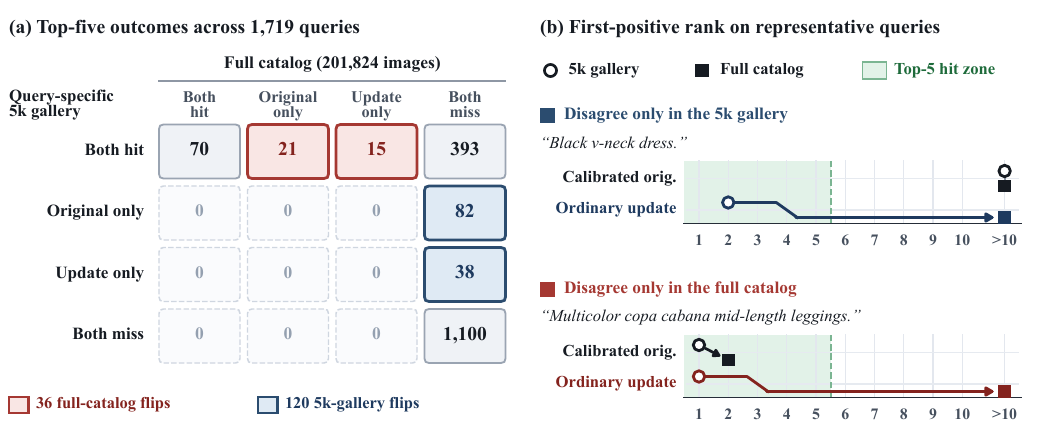}
\vspace{-4pt}
\caption{Query-level top-five transitions for CLIP ViT-L/14 on Fashion200K: (a) sampled 5k-gallery outcomes versus full-catalog outcomes, showing structural zeros from Corollary~1 and zero overlap between true and sampled flips; (b) representative first-positive rank shifts for 5k-only vs.\ full-catalog disagreements.}
\label{fig:s-query-transitions}
\end{figure*}

Complementing the three-seed summary in main paper Table~V, single-seed diagnostics below report the primary prespecified run. Table~\ref{tab:s-ablation} details step-count, training-volume, rank, layer-scope, and CLIP~B/16 sizing ablations over calibrated originals scoring 15,980, 15,246, 19,738, and 18,113 COCO dev hits on CLIP~L/14, CLIP~B/16, SigLIP~2, and GME-2B. Expanding source supervision $32\times$ to 32,768 captions or varying LoRA rank across $r\in[4,32]$ does not curb VisualNews overshoot, which worsens to $-4.76$ and $-3.34$ points, whereas adapting all text blocks instead of the last four triggers severe $-9.19$ to $-11.06$-point VisualNews collapse. On CLIP~B/16, COCO depth-5 negative flips drop from 297 under ordinary LoRA to 150 at dev-selected interpolated $\lambda^\ast=0.25$ with $a^\ast=0$, rising to 330--801 across $\lambda\in\{0.5,0.75,1\}$, and fall to 59, 28, and 16 across distilled $\beta\in\{0.5^\ast,1,2\}$ at $a^\ast=0$. Table~\ref{tab:s-pool-stress} reports the bitwise-verified calibrated-original pooling stress test on CLIP~L/14: confirming Corollary~1, every pooled rank satisfies $r_{\mathrm{pool}}\le r_{\mathrm{full}}$, giving non-negative bias that shrinks monotonically with pool size $N$ and remains within $+0.14$ Recall@5 points at $N=2{,}000$ even under $-11.06$-point all-layer drift. Tables~\ref{tab:s-sizes} and~\ref{tab:s-pool} list the full uniform-gallery and Fashion200K pooled counts plotted in main paper Fig.~6, and Fig.~\ref{fig:s-query-transitions} visualizes the zero-overlap top-five transitions between the 120 Query~5k flips and 36 full-catalog Fashion200K flips.

\parhead{Approximate search fidelity.}
Table~\ref{tab:s-hnsw} extends main paper Table~VI's indexing audit~\cite{hnsw,pq,asymq_tmm} across both target catalogs and two HNSW search budgets. At \texttt{efSearch} $=128$, approximate graph traversal already tracks VisualNews regressions within $0.700$ percentage points on CLIP~L/14 and $0.261$ on CLIP~B/16, yet can flip near-zero changes on sparse Fashion200K---turning GME-2B's $+0.058$ exact shift into $-0.116$. Raising \texttt{efSearch} to $512$ recovers exact three-decimal $\Delta\mathrm{Recall@5}$ across all four backbones on Fashion200K and bounds VisualNews discrepancy within $0.115$ points, confirming that high-recall graph search preserves top-of-page competition without full brute-force scans.  

\begin{table*}[t]
\centering
\caption{Calibrated-Original Reference Pooling Stress Test Under Severe CLIP ViT-L/14 Drift: Full-Catalog Paired $\Delta$R@$k$ Versus Upward Bias in Queries and Percentage Points Across Pool Sizes $N$.}\label{tab:s-pool-stress}
\scriptsize
\renewcommand{\arraystretch}{0.96}
\setlength{\tabcolsep}{0pt}
\begin{tabular*}{\textwidth}{@{\extracolsep{\fill}}llrrrrrr@{}}
\toprule
Catalog & Update variant & $k$ & Full $\Delta$R@$k$ & $N=500$ bias & $N=1{,}000$ bias & $N=2{,}000$ bias & $N=5{,}000$ bias \\
\midrule
VisualNews & Ordinary LoRA (last 4, r8) & 5 & $-2.41$ & $+1$ ($+0.01$) & $+1$ ($+0.01$) & $0$ ($0.00$) & $0$ ($0.00$) \\
(19,995 queries) & Full fine-tuning ($\lambda=1$) & 1 & $-3.34$ & $+4$ ($+0.02$) & $+2$ ($+0.01$) & $0$ ($0.00$) & $0$ ($0.00$) \\
 & Full fine-tuning ($\lambda=1$) & 5 & $-4.56$ & $+21$ ($+0.11$) & $+10$ ($+0.05$) & $+6$ ($+0.03$) & $+1$ ($+0.01$) \\
 & Full fine-tuning ($\lambda=1$) & 10 & $-4.95$ & $+44$ ($+0.22$) & $+17$ ($+0.09$) & $+3$ ($+0.02$) & $+1$ ($+0.01$) \\
 & Full fine-tuning ($\lambda=1$) & 50 & $-4.89$ & $+225$ ($+1.13$) & $+106$ ($+0.53$) & $+43$ ($+0.22$) & $+11$ ($+0.06$) \\
 & All-layer LoRA, rank 4 & 5 & $-10.60$ & $+94$ ($+0.47$) & $+55$ ($+0.28$) & $+28$ ($+0.14$) & $+13$ ($+0.07$) \\
 & All-layer LoRA, rank 8 & 1 & $-7.33$ & $+34$ ($+0.17$) & $+18$ ($+0.09$) & $+9$ ($+0.05$) & $+4$ ($+0.02$) \\
 & All-layer LoRA, rank 8 & 5 & $-11.06$ & $+112$ ($+0.56$) & $+61$ ($+0.31$) & $+28$ ($+0.14$) & $+12$ ($+0.06$) \\
 & All-layer LoRA, rank 8 & 10 & $-12.18$ & $+189$ ($+0.95$) & $+107$ ($+0.54$) & $+61$ ($+0.31$) & $+36$ ($+0.18$) \\
 & All-layer LoRA, rank 8 & 50 & $-11.61$ & $+575$ ($+2.88$) & $+313$ ($+1.57$) & $+169$ ($+0.85$) & $+76$ ($+0.38$) \\
 & All-layer LoRA, rank 16 & 5 & $-10.55$ & $+93$ ($+0.47$) & $+49$ ($+0.25$) & $+24$ ($+0.12$) & $+12$ ($+0.06$) \\
 & All-layer LoRA, rank 32 & 5 & $-9.19$ & $+73$ ($+0.37$) & $+42$ ($+0.21$) & $+19$ ($+0.10$) & $+11$ ($+0.06$) \\
\midrule
Fashion200K & Ordinary LoRA (last 4, r8) & 5 & $-0.35$ & $0$ ($0.00$) & $0$ ($0.00$) & $0$ ($0.00$) & $0$ ($0.00$) \\
(1,719 queries) & Full fine-tuning ($\lambda=1$) & 5 & $-1.34$ & $+1$ ($+0.06$) & $0$ ($0.00$) & $0$ ($0.00$) & $0$ ($0.00$) \\
 & All-layer LoRA, rank 4 & 5 & $-1.75$ & $+1$ ($+0.06$) & $+1$ ($+0.06$) & $0$ ($0.00$) & $0$ ($0.00$) \\
 & All-layer LoRA, rank 8 & 5 & $-1.92$ & $+2$ ($+0.12$) & $+1$ ($+0.06$) & $0$ ($0.00$) & $0$ ($0.00$) \\
 & All-layer LoRA, rank 8 & 50 & $-3.55$ & $+20$ ($+1.16$) & $+7$ ($+0.41$) & $+1$ ($+0.06$) & $0$ ($0.00$) \\
 & All-layer LoRA, rank 16 & 5 & $-1.86$ & $+1$ ($+0.06$) & $+1$ ($+0.06$) & $+1$ ($+0.06$) & $+1$ ($+0.06$) \\
 & All-layer LoRA, rank 32 & 5 & $-1.40$ & $+1$ ($+0.06$) & $+1$ ($+0.06$) & $0$ ($0.00$) & $0$ ($0.00$) \\
\bottomrule
\end{tabular*}
\end{table*}

\begin{table}[t]
\centering
\caption{Uniform Positive-Preserving Galleries for CLIP ViT-L/14: Expected Versus Observed Original Top-Five Hits and Paired $\Delta$R@5.}\label{tab:s-sizes}
\scriptsize
\renewcommand{\arraystretch}{1.00}
\setlength{\tabcolsep}{0pt}
\begin{tabular*}{\columnwidth}{@{\extracolsep{\fill}}rrrrrrr@{}}
\toprule
 & \multicolumn{3}{c}{Fashion200K (1,719)} & \multicolumn{3}{c}{VisualNews (19,995)} \\
\cmidrule(lr){2-4}\cmidrule(l){5-7}
Images & exp. & obs. & $\Delta$R@5 & exp. & obs. & $\Delta$R@5 \\
\midrule
1,000 & 1,009.8 & 1,010.1 & $-2.48$ & 18,567.8 & 18,568.9 & $-0.26$ \\
2,000 & 806.9 & 807.2 & $-2.57$ & 18,109.3 & 18,111.0 & $-0.51$ \\
5,000 & 576.5 & 576.2 & $-2.66$ & 17,304.2 & 17,306.2 & $-0.81$ \\
10,000 & 429.6 & 429.5 & $-1.87$ & 16,542.3 & 16,542.7 & $-1.15$ \\
20,000 & 308.3 & 306.0 & $-0.71$ & 15,614.7 & 15,614.2 & $-1.58$ \\
50,000 & 188.9 & 189.6 & $-0.17$ & 14,100.0 & 14,099.2 & $-2.26$ \\
100,000 & 131.4 & 129.8 & $-0.33$ & 12,740.0 & 12,747.0 & $-2.43$ \\
\midrule
\textbf{Full} & \multicolumn{2}{c}{\textbf{91}} & $\mathbf{-0.35}$ & \multicolumn{2}{c}{\textbf{8,950}} & $\mathbf{-2.41}$ \\
\bottomrule
\end{tabular*}
\end{table}

\begin{table}[t]
\centering
\caption{Reference-Pooled Galleries on Fashion200K: Top-Five Hits for Calibrated Original / Ordinary Update.}\label{tab:s-pool}
\scriptsize
\renewcommand{\arraystretch}{1.00}
\setlength{\tabcolsep}{0pt}
\begin{tabular*}{\columnwidth}{@{\extracolsep{\fill}}llrrr@{}}
\toprule
Reference encoder & Images & CLIP L/14 & CLIP B/16 & SigLIP 2 \\
\midrule
\textbf{Full catalog} & \textbf{201,824} & \textbf{91 / 85} & \textbf{48 / 42} & \textbf{490 / 494} \\
\midrule
Calibrated original & 500 / 5,000 & 91 / 85 & 48 / 42 & 490 / 494 \\
\midrule
One held-out & 500 & 103 / 101 & 56 / 53 & 699 / 702 \\
backbone & 1,000 & 99 / 92 & 52 / 45 & 617 / 629 \\
 & 2,000 & 95 / 86 & 51 / 44 & 563 / 572 \\
 & 5,000 & 91 / 85 & 48 / 43 & 527 / 528 \\
\midrule
Two held-out & 5,000 & 91 / 85 & 48 / 43 & 508 / 516 \\
backbones & & & & \\
\bottomrule
\end{tabular*}
\end{table}

\begin{table}[t]
\centering
\caption{Approximate HNSW Auditing Fidelity at $\mathrm{efSearch}=128$ Versus $512$: Paired Percentage-Point $\Delta$R@5 Relative to Exact Search.}\label{tab:s-hnsw}
\scriptsize
\renewcommand{\arraystretch}{0.98}
\setlength{\tabcolsep}{0pt}
\begin{tabular*}{\columnwidth}{@{\extracolsep{\fill}}llrrr@{}}
\toprule
Catalog & Backbone & Exact & \texttt{efSearch} 128 & \texttt{efSearch} 512 \\
\midrule
Fashion200K & CLIP L/14 & $-0.349$ & $-0.465$ & $-0.349$ \\
            & CLIP B/16 & $-0.349$ & $-0.233$ & $-0.349$ \\
            & SigLIP 2  & $+0.233$ & $+0.175$ & $+0.233$ \\
            & GME-2B    & $+0.058$ & $-0.116$ & $+0.058$ \\
\midrule
VisualNews  & CLIP L/14 & $-2.406$ & $-1.705$ & $-2.291$ \\
            & CLIP B/16 & $-2.156$ & $-1.895$ & $-2.126$ \\
            & SigLIP 2  & $-2.056$ & $-2.096$ & $-2.031$ \\
            & GME-2B    & $+0.070$ & $+0.075$ & $+0.050$ \\
\bottomrule
\end{tabular*}
\end{table}

\section{Second Source Collection and Qwen3-VL Diagnostics}\label{sec:s-qwen}

\begin{figure}[t]
\centering
\includegraphics[width=\columnwidth]{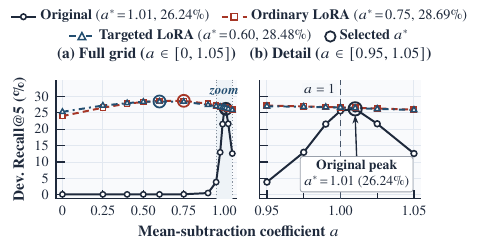}
\vspace{-4pt}
\caption{MS-COCO development Recall@5 across centering weight $a$ for Qwen3-VL-8B-Instruct: (a) full sweep comparing unmodified, ordinary LoRA, and hub-targeted LoRA encoders; (b) detail near $a=1$ highlighting the sharp centering peak of the unmodified encoder at $a^\ast=1.01$.}
\label{fig:s-qwen-calibration}
\end{figure}

\noindent\textbf{Fashion200K as source collection.}
Trained on disjoint seed-42 Fashion200K train and dev splits of 8,192 captions each across 9,129 and 9,473 products---strictly disjoint from the 1,788 test products---ordinary CLIP~L/14's dev top-5 hits collapsed from 1,627 to 832 despite training loss falling from $2.57$ to $1.99$, dropping full Recall@5 by 3.37 points on Fashion200K, 8.15 on COCO, 10.04 on VisualNews, and 4.25 on RSICD and confirming that source dev recall flags unsafe updates. Distilled LoRA at $\beta=1$ stayed within 0.12 points on COCO, Fashion200K, and RSICD while gaining $+0.49$ on VisualNews. Among 131,072 mined hard negatives, 34\% shared the positive's category, 1.8\% exceeded 0.95 cosine similarity, and 13 were byte-identical; filtering near-duplicates moved dev hits by four queries and target Recall@5 by $\le 0.13$, implicating broader false negatives~\cite{falseneg_tmm,tripart_tmm}.

\parhead{Qwen3-VL-8B-Instruct contrasting encoder.}
On generative Qwen3-VL-8B-Instruct~\cite{qwen}---revision \texttt{0c351dd0} with mean-pooled 4,096-D unit vectors---we compared ordinary LoRA against a \emph{targeted} variant replacing eight hard negatives with frequent COCO-training visual hubs plus a centered-original cosine penalty, alongside 512-step student distillation from equal-weight two-pass fusion. Because raw generative embeddings suffer extreme cone anisotropy, matched COCO calibration selects a sharp peak at $a^\ast=1.01$ for the unmodified encoder in Fig.~\ref{fig:s-qwen-calibration}, reaching 26.24\% on dev and 26.76\% on the 6,662 held-out queries. Ordinary LoRA at $a^\ast=0.75$ and targeted LoRA at $a^\ast=0.60$ lift held-out Recall@5 by $+2.81$ [$+1.91$, $+3.68$] and $+2.46$ points [$+1.63$, $+3.30$] to 29.57\% and 29.23\%, whereas omitting calibration drops direct scores to 23.82\% and 25.19\%; parameter-free self-calibration reaches 29.08\% and 28.94\%, and student distillation matches two-pass fusion at 29.30\%--29.53\% in a single pass. Under matched calibration, unlabeled top-50 visual hub returns at rank one fall from 1,294 on the original to 1,058 under ordinary LoRA and 958 under targeted LoRA, a further $-1.50$-point reduction [$-1.99$, $-1.03$], while across 1,327 ECCV Caption~\cite{eccvcaption} queries, $a=0$ targeted LoRA matches the $a=1$ centered original under standard labels at 395 vs.\ 398 hits and gains $+2.26$ points [$-0.38$, $+4.81$] at 912 vs.\ 882 under expanded labels.

On full Fashion200K, where unadapted Qwen retrieves top-five hits on under 1\% of queries with median positive rank $\approx 7{,}700$, sampled 5k galleries invert full-catalog conclusions: top-five hits drop from 8 to 2 and 4 on the full catalog for original, ordinary, and targeted encoders, yet rise from 107 to 126 and 138 on Query~5k---closely tracking Proposition~1's predictions of 95.9, 116.7, and 122.5 because deep ranks improve on 900 vs.\ 818 queries at $p=0.05$ and 930 vs.\ 788 at $p<0.001$. Across 20 orderings, sharing one 5k panel doubles original hit-count standard deviation from 4.4 to 9.2 via shared visual hubs, while target-gallery NNN~\cite{nnn} yields 0 full-catalog hits versus 17, or 0.99\%, for a regularized spectral transform fitted on source queries and unlabeled target images.

\section{Human Relevance Audit and Qualitative Recovery}\label{sec:s-fashion-audit}

\begin{table*}[t]
\centering
\caption{Blinded Three-Rater Audit of Unlabeled Rank-One Fashion200K Images for CLIP ViT-L/14 Across Top-Ten Flip Strata. Final Columns Count Queries With Adjudicated Rank-One Clear Matches, With Unanimous Initial Clear Matches in Parentheses.}\label{tab:s-fashion-human}
\scriptsize
\renewcommand{\arraystretch}{1.00}
\setlength{\tabcolsep}{0pt}
\begin{tabular*}{\textwidth}{@{\extracolsep{\fill}}lrrccrrrrrrr@{}}
\toprule
 & & & \multicolumn{3}{c}{Initial raters (0/1/2/U)} & \multicolumn{4}{c}{Final pair score} & \multicolumn{2}{c}{Top-1 $=2$ (unan.)} \\
\cmidrule(lr){4-6}\cmidrule(lr){7-10}\cmidrule(l){11-12}
Stratum & Queries & Pairs & Rater A & Rater B & $\kappa$ & 0 & 1 & 2 & U & Orig. & Upd. \\
\midrule
Loss      & 33  & 50  & 14/2/30/4  & 1/23/26/0 & 0.130 & 2  & 26 & 22 & 0 & 12 (12) & 15 (12) \\
Gain      & 20  & 27  & 4/3/18/2   & 1/13/13/0 & 0.057 & 3  & 11 & 13 & 0 & 10 (6)  & 8 (6)   \\
Unchanged & 50  & 77  & 32/3/34/8  & 1/50/25/1 & 0.217 & 8  & 46 & 22 & 1 & 12 (10) & 16 (14) \\
\midrule
\textbf{Total} & \textbf{103} & \textbf{154} & 50/8/82/14 & 3/86/64/1 & 0.181 & 13 & 83 & 57 & 1 & \textbf{34 (28)} & \textbf{39 (32)} \\
\bottomrule
\end{tabular*}
\end{table*}

\begin{figure*}[t]
\centering
\includegraphics[width=0.635\textwidth]{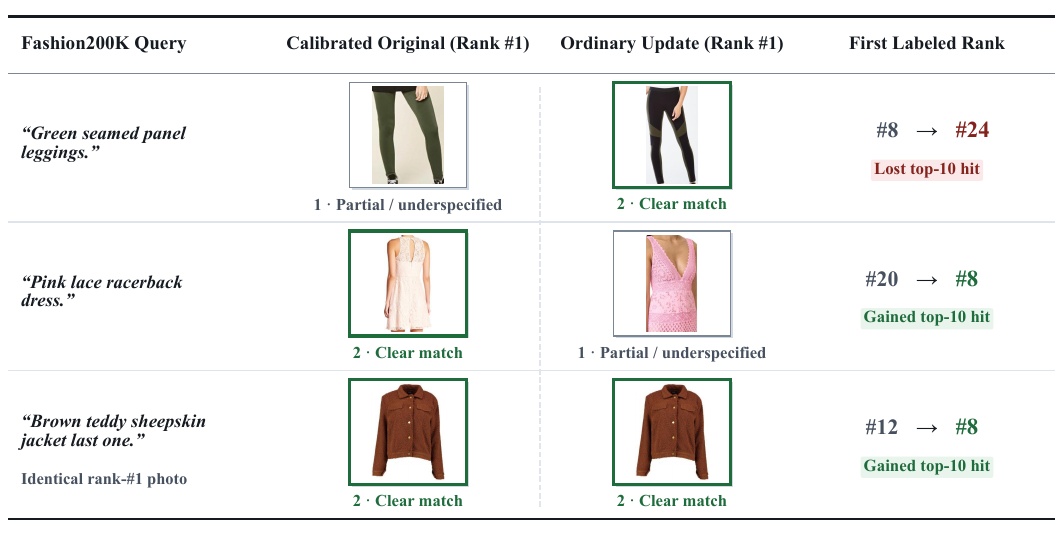}
\vspace{-4pt}
\caption{Paired Fashion200K rank-one returns before and after the ordinary CLIP ViT-L/14 update, showing adjudicated human relevance scores alongside the full-catalog rank shift of the single benchmark-labeled product ID.}
\label{fig:s-fashion-audit}
\end{figure*}

\begin{figure*}[t]
\centering
\includegraphics[width=0.635\textwidth]{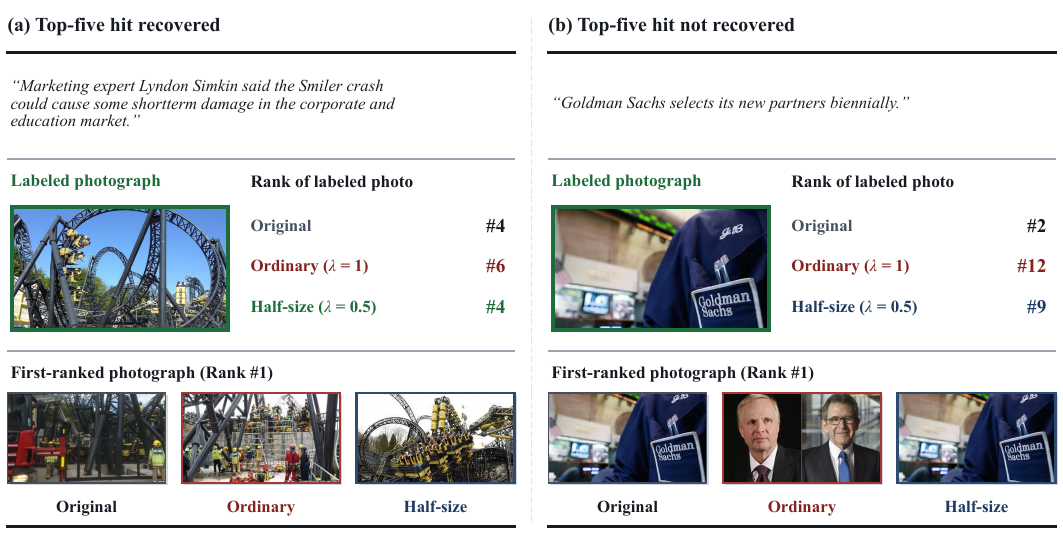}
\vspace{-4pt}
\caption{Qualitative VisualNews~\cite{visualnews} examples for CLIP ViT-L/14 comparing original, $\lambda=1$ ordinary, and $\lambda^\ast=0.5$ scaled rankings: (a) top-five recovery where scaling restores a broken hit; (b) apparent benchmark miss where scaling restores a near-duplicate wire photo at rank~1 under an unlabeled image ID.}
\label{fig:s-visualnews-recovery}
\end{figure*}

To measure label incompleteness on Fashion200K, we audited unlabeled rank-one returns of calibrated original versus ordinary COCO-updated CLIP~L/14 across the full catalog. Stratifying all 1,719 queries by labeled top-ten hit change, we took complete censuses of all 33 \emph{Loss} and 20 \emph{Gain} queries plus 50 \emph{Unchanged} queries sampled without replacement from 1,666. From 206 encoder--query returns, excluding 4 already-labeled original positives---1 Loss and 3 Unchanged---and deduplicating 48 identical rank-one photos across 15 Loss, 13 Gain, and 20 Unchanged queries left 154 unique unlabeled pairs across 150 images and 103 queries.

Two blinded raters independently scored all 154 pairs in separate random orders as 2 for same product or clear match, 1 for partial match or underspecified description, 0 for mismatch, or U for unjudgeable: exact four-way agreement was 55/154, or 35.7\%, including 47 unanimous 2s across 38/103 queries, with linear-weighted Cohen's $\kappa=0.181$ over 140 mutually ordinal pairs in Table~\ref{tab:s-fashion-human}. Because Rater~A used category~1 sparingly versus Rater~B, 84 of the 99 disagreements involved category~1, whereas binary clear-match agreement reached 102/154, or 66.2\%, with unweighted $\kappa=0.332$.

A third blinded rater independently adjudicated all 99 disagreements, assigning 78 to 1, 11 to 0, 10 to 2, and 0 to U. Adjudication remained conservative on clear matches, yielding 57 final clear-match pairs---below both initial raters' totals and adding only 10 beyond the 47 unanimous 2s. Across Table~\ref{tab:s-fashion-human}, the update surfaced more unlabeled rank-one clear matches on nominal Loss queries while the original already surfaced clear matches on half of nominal Gain queries; counting the 4 labeled positives, total rank-one clear matches across the 103 stratified queries are virtually tied at 38 original versus 39 update, with 29 shared, 9 original-only, and 10 update-only. As Fig.~\ref{fig:s-fashion-audit} illustrates, unlabeled rank-one photos satisfy fine garment attributes---such as green seamed leggings, a pink lace racerback dress, or an identical brown shearling jacket---even while the single benchmark-labeled SKU shifts across ranks 8--24; because Loss and Gain are censuses whereas Unchanged samples 50/1,666 queries, pooled totals describe this stratified sample rather than population-weighted rates. Fig.~\ref{fig:s-visualnews-recovery} complements this audit on VisualNews: unscaled $\lambda=1$ LoRA over-weights generic everyday cues, replacing the \emph{Smiler} roller-coaster crash scene and \emph{Goldman Sachs} trading-floor photo at rank~1 with unrelated crowd or portrait shots, whereas source-selected scaling at $\lambda^\ast=0.5$ restores fine-grained named-entity alignment---recovering the labeled coaster hit at rank~4 in panel~(a) and placing a differently framed wire-photo duplicate at rank~1 in panel~(b).

\bibliographystyle{IEEEtran}
\bibliography{references}